%% file: main.tex
\documentclass[a4paper, 11pt]{article}
\usepackage{geometry}
\usepackage[colorlinks=true, allcolors=blue]{hyperref}

\usepackage[english]{babel}
\usepackage{tabularx}
\usepackage{bbm}
\usepackage{algorithm}
\usepackage{algpseudocode}
\usepackage{multirow}
\usepackage{import}
\usepackage{todonotes}
\usepackage{comment}
\usepackage{booktabs}
\usepackage{subcaption}
\usepackage{colortbl}
\usepackage{biblatex}
\usepackage{amsmath, amssymb, stmaryrd, bbold, braket, amsfonts}

\title{Monte Carlo Estimation of Earliest Activation Sites and Scar Assessment in Electrocardiographic Imaging}

\author {Luc de Montella$^{1}$, Emma Lagracie$^{1}$, Laura R Bear$^{2}$\\
\ \\ 
$^1$ Otto von Guericke University Magdeburg, Magdeburg, Germany. \\
$^2$ University of Bordeaux, INSERM, CRCTB, U-1045, IHU Liryc, Bordeaux, France}

\begin{document}

\maketitle
\begin{abstract}
Non-invasively recovering the sources of cardiac arrhythmias, such as premature ventricular contractions (PVCs), can guide their ablation and shorten the invasive procedure. Existing inverse approaches typically return a single deterministic solution, and therefore do not quantify the uncertainty arising from the ill-posedness of the inverse problem, uncertain biophysical parameters and measurement noise. We propose a Bayesian framework, based on a reversible-jump Markov chain Monte Carlo sampler, that jointly reconstructs the earliest activation sites, quantifies the uncertainty on their number and locations, and assesses the presence of a scar. The method was first evaluated on synthetic data with increasing levels of modeling error, then on in-vivo datasets. On experimental and clinical data, the method reduced the localization error of epicardial ectopies compared with a deterministic baseline.

\textbf{Relevance to Life Sciences} Our method provides clinically relevant indicators to help clinicians plan the ablation of ventricular arrhythmias. Posterior probability maps of the earliest activation sites delineate candidate regions for the arrhythmia origin, whose size reflects the confidence in the localization. We also assess the presence of tissue scars, by estimating the posterior probability of several candidate scar configurations.

\textbf{Mathematical Content} For proposed sets of earliest activation sites, the activation front is represented as a union of geodesic balls centered on these sites. Their time-varying radii form a low-dimensional hidden state, which is marginalized with an unscented Kalman filter to approximate the likelihood of this set. This likelihood is embedded in a reversible-jump Markov chain Monte Carlo sampler, allowing posterior inference on both the number and the locations of the sites. Candidate geodesic metrics incorporating possible scars are added to the sampler state, yielding the posterior probability of each scar hypothesis.
\end{abstract}


\section*{Introduction}

\input{sections/introduction}

\section{Cardiac Electrophysiology and the ECGi inverse Problem} \label{sec:model}
\subsection{Cardiac electrophysiology forward model}
The reference equations for describing the electrical activity of the heart is the bidomain model \cite{tung1978bi, bourgault2009existence, collin2018mathematical}. We present here the equations of the bidomain model with bath, which include the coupling with a conductive surrounding bath around the heart e.g. the torso. We denote the heart and torso domains $\Omega_H$ and $\Omega_T$ respectively, and the union domain $\Omega = \bar{\Omega}_H \cup \bar{\Omega}_T$. 
The transmembrane voltage~$v\in H^1(\Omega_H)$ and the extracellular and extracardiac potential~$u \in H^1(\Omega)$ satisfy the following equations, written in a non-dimensional form: for all $t \in [0, T_f]$,
\begin{equation}
    \left \{ 
    \begin{aligned}
        &\text{div}(\sigma_i \nabla (u + v)) = \partial_t v + f(v, t) + s(t)& \text{in } \Omega_H,\\
        &\text{div}((\sigma_i+\sigma_e) \nabla u) = -\text{div}(\sigma_i \nabla v)& \text{in } \Omega_H,\\
        & \text{div}(\sigma_T \nabla u) = 0 & \text{in } \Omega_T,\\
        &\sigma_i \nabla (u+v) \cdot n = 0 & \text{on } \partial \Omega_H,\\
        & \sigma_T \nabla u \cdot n  = 0 & \text{on } \Gamma_T,
    \end{aligned}
    \right.
    \label{bidomain full}
\end{equation}where $\sigma_{i, e, T}$ are scaled conductivity tensors of the intracellular, extracellular and torso domains respectively, and $f$ is a scaled ionic current, that also depends on a set of coupled ODEs \cite{beeler1977reconstruction, ten2004model, mitchell2003two}, and $s(t)$ is a stimulation term that is usually localized in space and time. 
Following a stimulation, the reaction term induced by the ionic currents allows the propagation of a cardiac action potential on the transmembrane voltage with a very characteristic shape of a sharp depolarisation -- or activation -- front, followed by a plateau phase and a smoother repolarization front \cite{keener2009Physio}. In this work, we focus on the electrical activation of the heart, which restricts the action potential to its depolarization and plateau phases. Due to the diffusion terms, the activation front propagates to all cardiac cells during the activation sequence, which can be visualized with activation maps i.e. maps indicating the local activation time (AT) of each point of the heart. On body surface potentials ($u_{\Gamma_T}$), the time interval of the activation of the heart can be identified through the QRS: a characteristic deflection shape in the temporal recordings, which bounds correspond to the beginning and end of the activation propagation. 

In the case of PVCs, the activation of the heart is triggered by an abnormal stimulation on a point of the heart, the ectopic origin. Localizing the earliest activation site, ie the point with the lowest activation time, thus allows to localize the pathological source.

\subsection{Deterministic ECGi formulations}
The inverse problem of electrocardiography, or ECGi, aims at recovering the electrical activity of the heart, and especially the activation sequence of the heart, from non-invasive torso measurements. Although the activation of the heart cells can be read primarily on the transmembrane voltage, only the trace on the torso surface $\Gamma_T$ of the extracadiac potential can be measured. Consequently, the problem of ECGi is generally formulated as a least-square problem which minimizes a data fitting term on the torso surface, and subject to a PDE constraint linking the inaccessible heart source $X$ containing the activation information with the (noisy) extracardiac body surface potential trace observations $\mathbf{y}$:
\begin{equation}
\label{optim ECGi}
    \underset{X}{\text{arg min } } \| \mathcal T(X)- \mathbf{y}\|_{\Gamma_T}^2 + \varepsilon_{reg} R(X).
\end{equation}The heart source $X$ can be the transmembrane voltage $v$, the extracellular potential $u$, or even the activation map of the heart. The PDE constraint $\mathcal T$ is called a source model. It is usually derived from the bidomain equations, and its choice depend on the available  mesh of the heart, as well as on the unknown source term $X$ to be retrieved. Even though the chosen source term and source model influence the mathematical properties of this inverse problem --in particular the non-uniqueness \cite{kalinin2023uniqueness} --, the ECGi problem remains strongly ill-posed, and lacks existence and stability \cite{belgacem2007cauchy}. Therefore, a regularization term $R(X)$ is added to the optimization problem, ensuring the existence and uniqueness of a solution to the optimization problem.

\subsubsection{Potential-based methods}
\label{sec:potential based methods}
Potential based methods are the most usual formulations of the ECGi problem. In particular, the ECGi problem is usually reduced to solving a Cauchy problem for the Laplace equation in the torso \cite{bear2015introduction}. In the formalism of \eqref{optim ECGi}, the source term is thus the trace $u_H$ of the extracellular potential on the epicardial surface of the heart $\Gamma_H$, and the source model (or transfert matrix when discretized) $\mathcal T$ is the following Laplace equation
\begin{equation}
\label{laplace}
    \left \{ 
    \begin{aligned}
    &-\operatorname{div}(\sigma_T \nabla u) = 0  & \text{in } \Omega_T,\\
    &u = u_H & \text{on } \Gamma_H,\\
    &\sigma_T \nabla u\cdot n = 0 & \text{on } \Gamma_T,
\end{aligned}
    \right.
\end{equation}operator. Other formulations solve the problem in terms of source transmembrane voltage on the epicardial surface, in that case the source term is the surface transmembrane voltage, and the operator $\mathcal T$ corresponds to the epicardial model \cite{lagracie2026epicardial} or the equivalent dipole layer \cite{geselowitz1992description}. These models apply for a known surface geometry of the heart only. When dealing with volume reconstructions, the primary unknown $X$ is usually the transmembrane voltage throughout the myocardial wall, and the source model is simply the static equilibrium of the bidomain equations
\begin{equation} \label{bidomain}
    \left \{ 
    \begin{aligned}
        &\text{div}(\sigma \nabla u) = -\text{div}(\sigma_i \nabla v) \chi_{\Omega_H}& \text{in } \Omega,\\
        & \sigma_T \nabla u \cdot n  = 0 & \text{on } \Gamma_T,
    \end{aligned}
    \right.
\end{equation}where $\sigma = (\sigma_i+\sigma_e) \chi_{\Omega_H} + \sigma_T \chi_{\Omega_T} $ \cite{he2003noninvasive, vicentepuig2026}. 

All these formulations are static. Consequently, activation maps are computed from a post-treatment of the concatenated reconstructions obtained from different time steps \cite{schuler2021reducing}, which also has a non-negligible impact on the retrieved activation maps and information \cite{Duchateau2016}. 

\subsubsection{Activation time based methods}
Other activation time based methods formulate the optimization problem \eqref{optim ECGi} directly in terms of activation times \cite{ravon2019impact, van2009non, grandits2021geasi}. In that case, the unknown $X$ is the activation map of the heart, and a nonlinear source model $\mathcal T$, relying on an explicit relationship between the depolarization front shape and the transmembrane voltage, is mapping the activation front to the observed potentials. Indeed, due to its very characteristic time course, the shape of the transmembrane voltage can be represented with acceptable accuracy using a predefined template, function of the depolarization front. This template can be a smoothed Heaviside or a hyperbolic tangent in the activation time for instance \cite{lagracie2026particle, grandits2021geasi}.
\label{sec:activation time based methods}

\input{sections/likelihood}

\input{sections/mcmc}

\section{Numerical Results}
\label{sec:results}

We evaluate the method in two complementary settings. We first use simulated data (Section~\ref{subsec:simulated_data}), for which the ground truth is known. Against it, we assess the posterior probability maps of the earliest activation sites, for one or two stimulation sites and under increasing levels of modeling error, as well as the ability of the sampler to detect a scar responsible for a conduction line of block. We then test the method under realistic conditions, with unknown conductivities and segmentation errors, on in-vivo porcine and clinical data (Section~\ref{subsect:clinical_resualts}). There, we compare its localization accuracy with that of classical potential-based reconstructions, and relate the size of the high posterior probability regions to the dimensions of clinical ablation targets.

\subsection{Simulated data}\label{subsec:simulated_data}

\subsubsection{Description and methods}

\paragraph{Synthetic data} Synthetic data are simulated with the bidomain model~\eqref{bidomain full} coupled with the Mitchell--Schaeffer ionic model~\cite{mitchell2003two}. The simulations use a volume mesh of the heart and torso, hereafter called the \textit{forward mesh}, with 44\,156 nodes in total, of which 17\,523 are myocardial nodes and 2\,882 are torso surface nodes. The model is discretized in space with $P^1$ Lagrange finite elements and in time with an SBDF2 scheme~\cite{ethier2008semi}. We simulated two types of data. For \textit{isotropic} data, the conductivity tensors in the heart are isotropic: $\sigma_i = I_3$, $\sigma_e = 3 I_3$ and $\sigma_T = 2 I_3$. For \textit{anisotropic} data, fiber orientations are generated with the rule-based method of~\cite{bayer2012novel}, and the conductivities along the fiber direction ($\ell$) and in the transverse direction ($t$) are taken from~\cite{potse2018scalable}: $\sigma_i^\ell = \sigma_e^\ell = 3$, $\sigma_i^t = 0.3$, $\sigma_e^t = 1.2$, with $\sigma_T = 2 I_3$ in the torso.

To assess earliest activation site localization, we defined four stimulation sites: \textit{RVOT}, \textit{LV}, \textit{RV} and \textit{APEX}, corresponding to pacing in the right ventricular outflow tract, the left ventricle, the right ventricle and the apex, respectively. These sites are combined into four test cases: two with a single stimulation site (\textit{RVOT} and \textit{LV}) and two with simultaneous stimulation at two sites (\textit{RV+APEX} and \textit{RVOT+APEX}).
\begin{figure}[h!]
    \centering
    \begin{minipage}{0.7\textwidth}
    \begin{subfigure}{0.49\textwidth}
        \centering
        \includegraphics[width=0.5\textwidth]{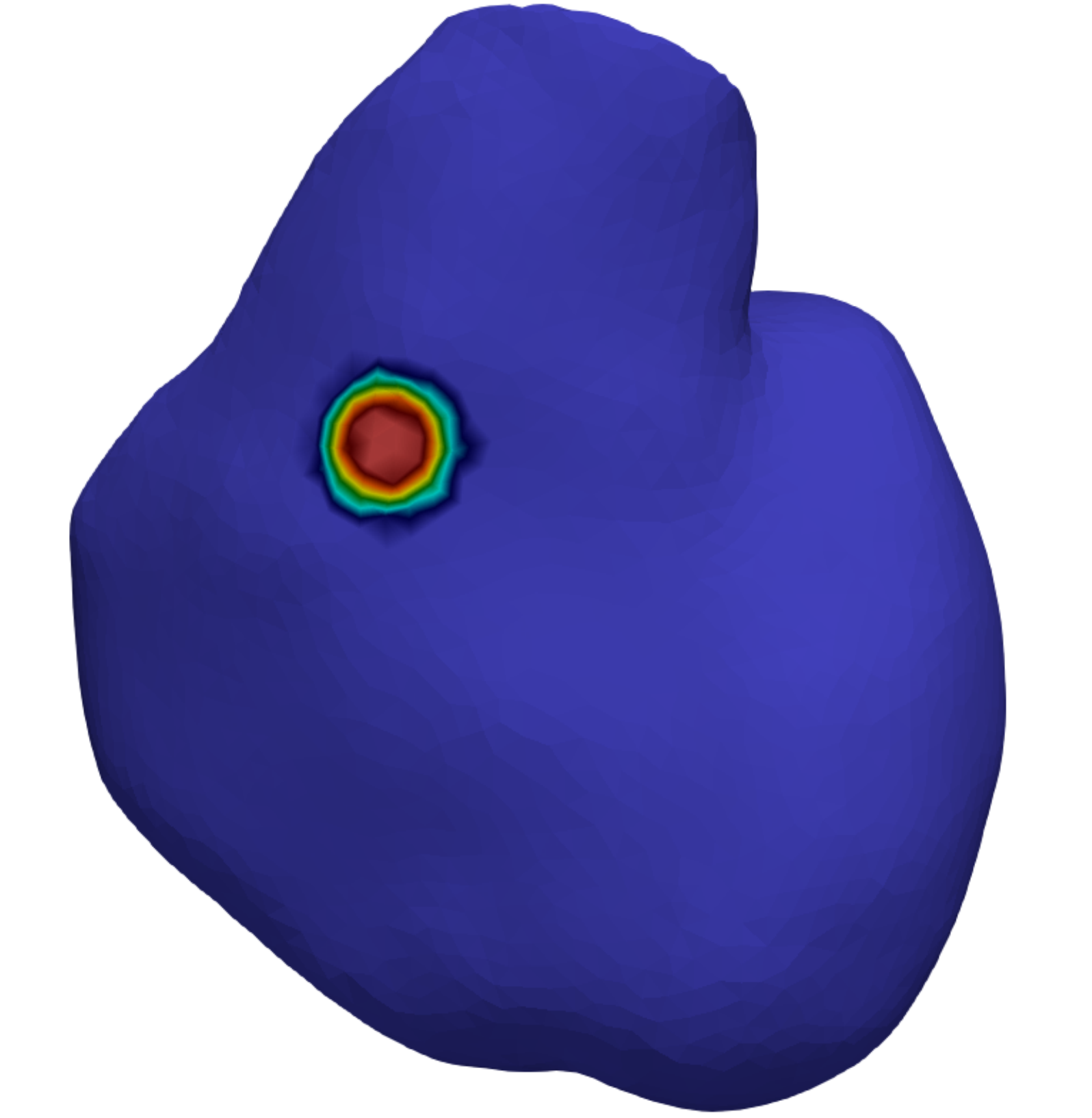}
        \caption{Applied stimuli for the \textit{BlockRV} case}
        \label{fig:stim blockRV}
    \end{subfigure}
    \hfill
    \begin{subfigure}{0.49\textwidth}
        \centering
        \includegraphics[width=0.5\textwidth]{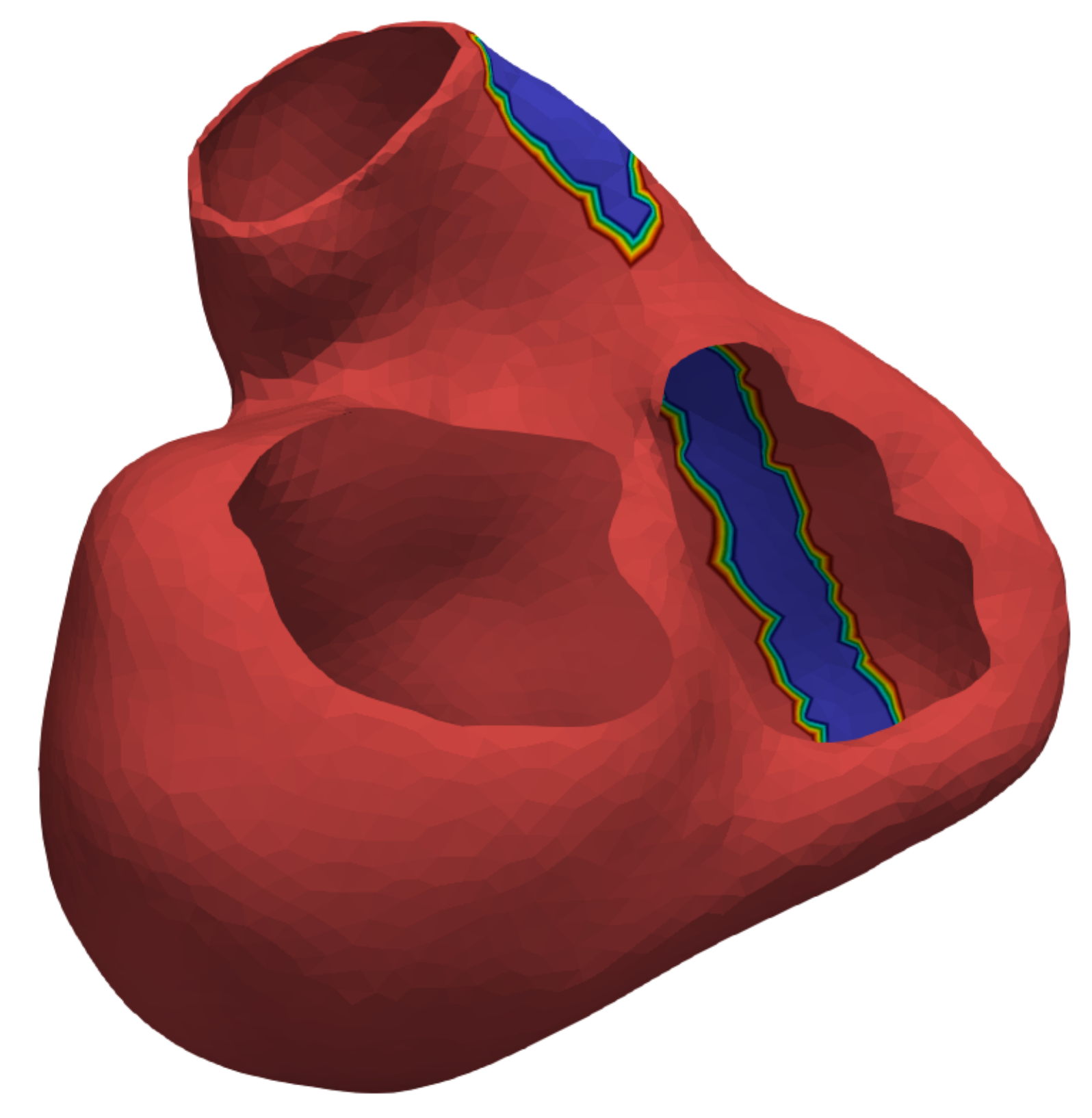}
        \caption{Conduction block for the \textit{BlockRV} case}
        \label{fig:block blockRV}
    \end{subfigure}
    \vfill
    \begin{subfigure}{0.49\textwidth}
        \centering
        \includegraphics[width=0.55\textwidth]{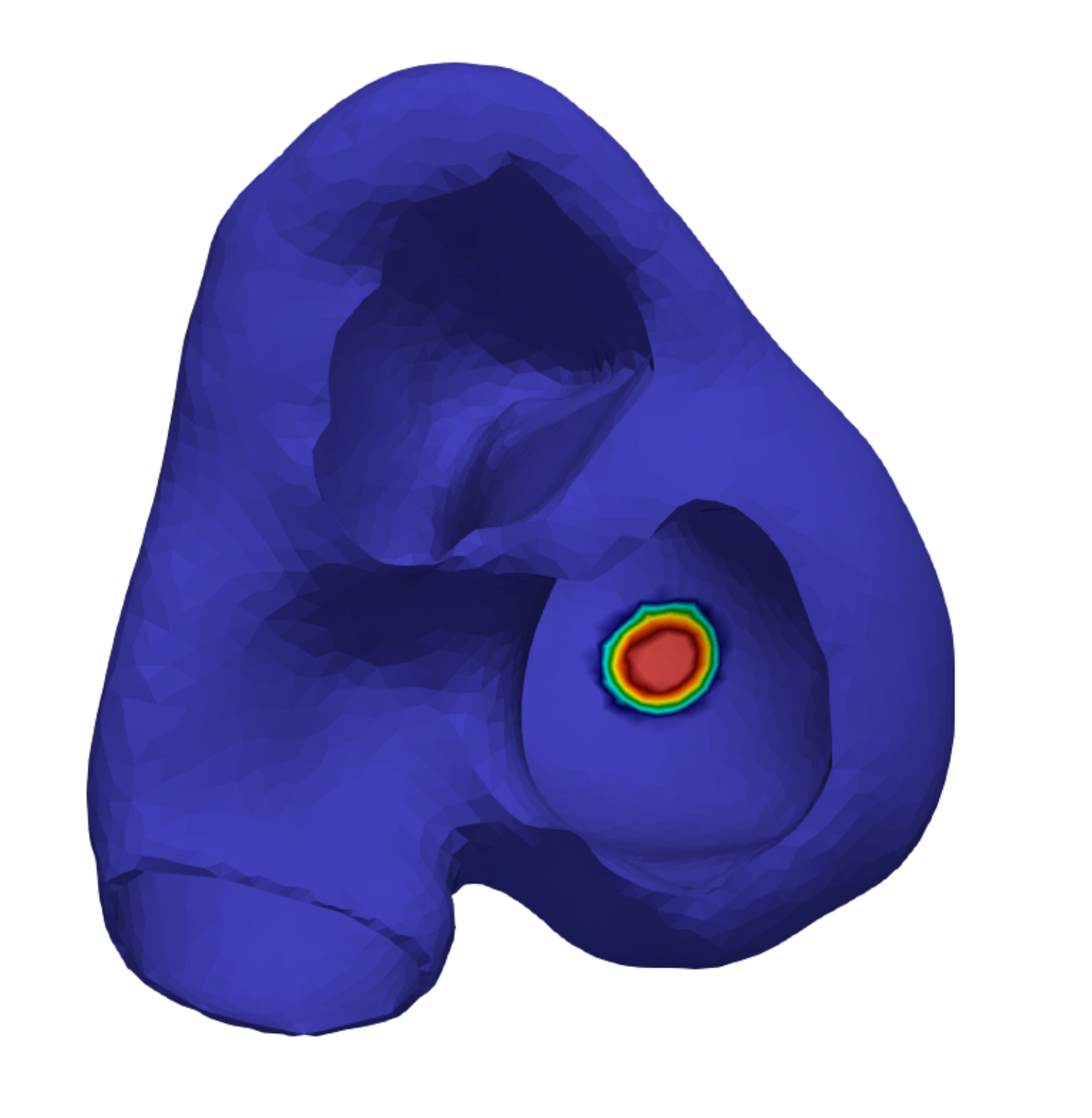}
        \caption{Applied stimuli for the \textit{BlockAPEX} case}
        \label{fig:stim blockAPEX}
    \end{subfigure}
    \hfill
    \begin{subfigure}{0.49\textwidth}
        \centering
        \includegraphics[width=0.55\textwidth]{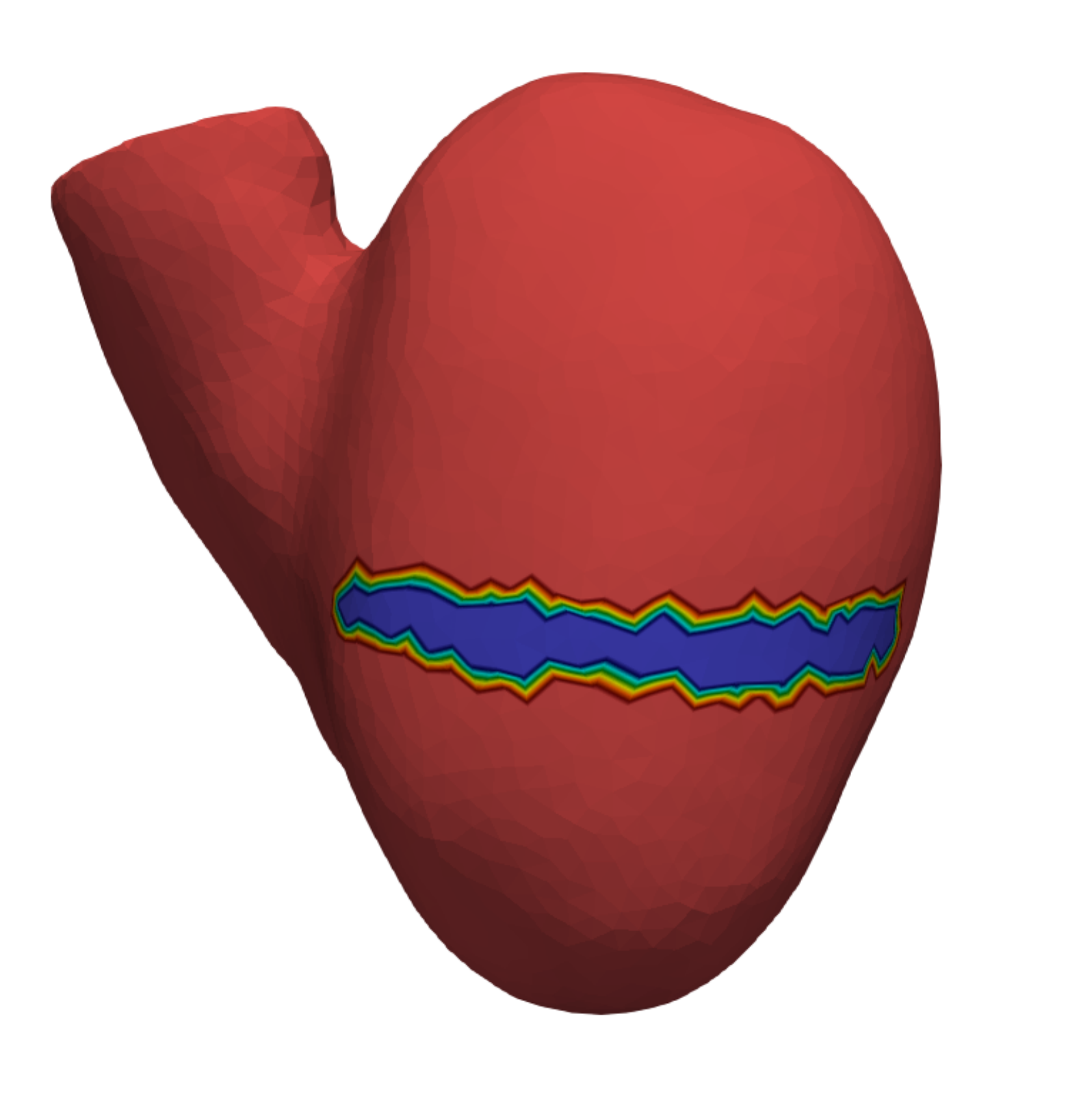}
        \caption{Conduction block for the \textit{BlockAPEX} case}
        \label{fig:block blockAPEX}
    \end{subfigure}  
    \end{minipage}
    \caption{Configuration of the line of block assessment test cases}
    \label{fig:blocks config}
\end{figure} 

To assess the detection of conduction lines of block, we designed two test cases: \textit{BlockRV}, with a stimulation on the right ventricle, and \textit{BlockAPEX}, with a stimulation near the apex of the left ventricle. Both configurations are shown in Figure~\ref{fig:blocks config}. In each case, the stimulation site and the scar were positioned so as to produce a line of block in the true activation map. The scar is modelled by reducing the electrical conductivity of the heart by 90\% locally.

The data are obtained from the trace of the simulated extracardiac potential $u$ on the torso surface of the forward mesh, to which we add 4\% Gaussian noise. Simulated BSPM electrode data are then obtained by randomly selecting 200 points from this noisy body surface potential.

\paragraph{Inverse setting}
\begin{figure}[h!]
    \centering
    \begin{minipage}{1\textwidth}
    \begin{subfigure}{0.32\textwidth}
        \centering
        \includegraphics[width=0.5\textwidth]{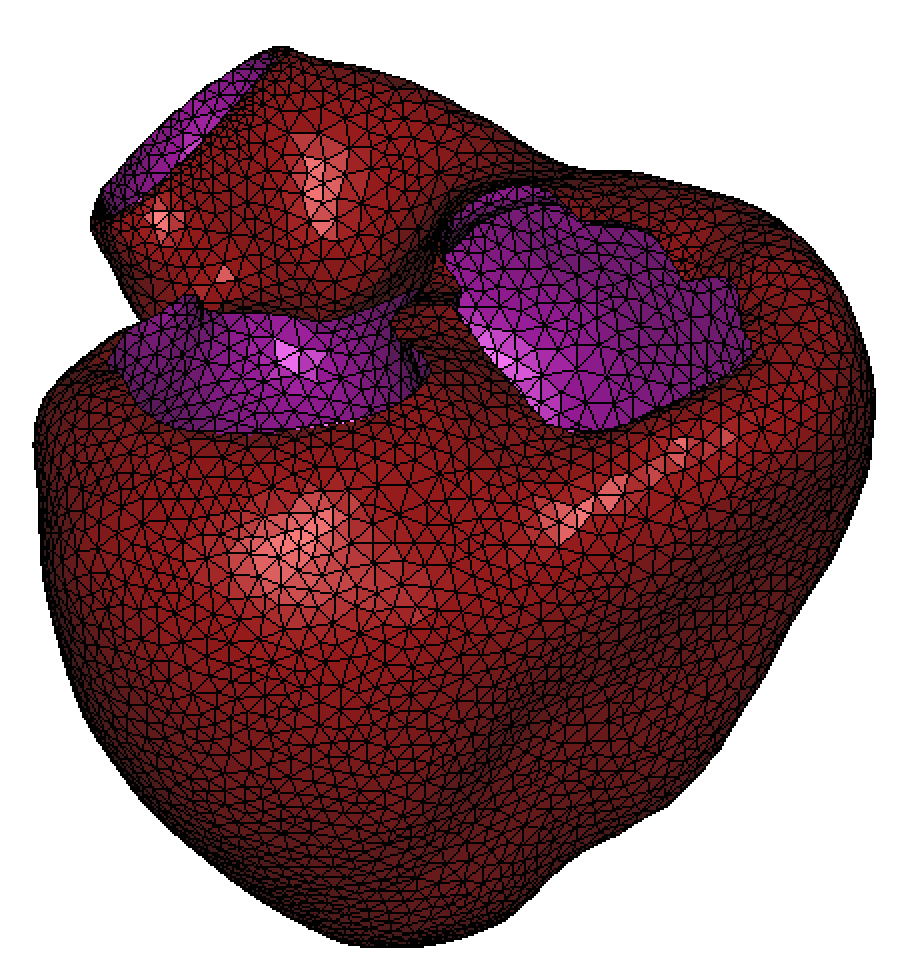}
        \caption{Bidomain forward heart mesh}
    \end{subfigure}
    \hfill
    \begin{subfigure}{0.32\textwidth}
        \centering
        \includegraphics[width=0.5\textwidth]{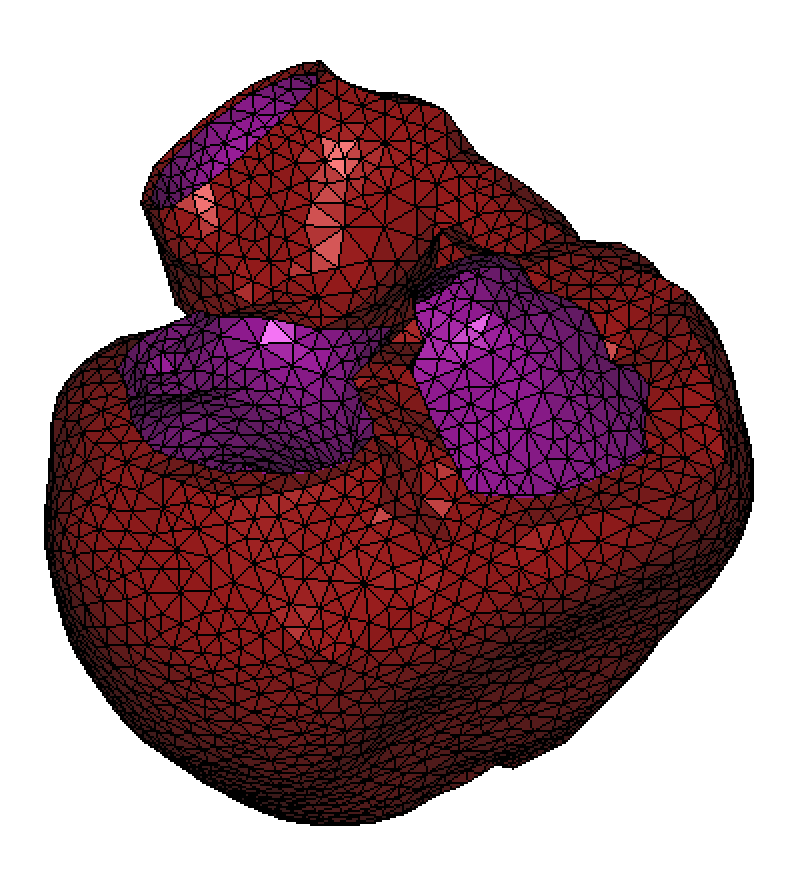}
        \caption{Volume inverse heart mesh}
    \end{subfigure}
    \hfill
    \begin{subfigure}{0.32\textwidth}
        \centering
        \includegraphics[width=0.5\textwidth]{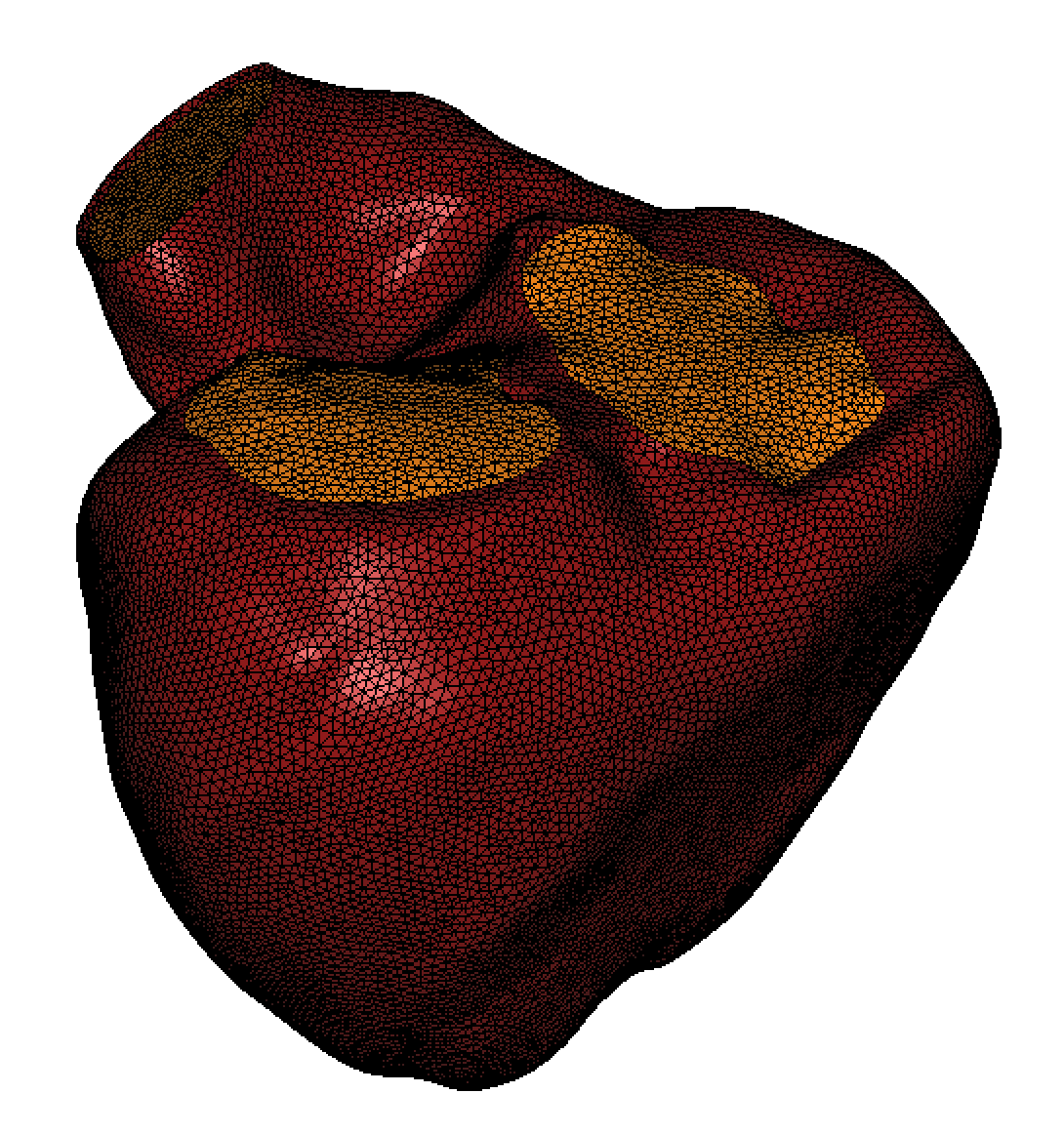}
        \caption{Surface inverse heart mesh}
    \end{subfigure}
    \vfill
      \begin{subfigure}{0.32\textwidth}
        \centering
        \includegraphics[width=0.5\textwidth]{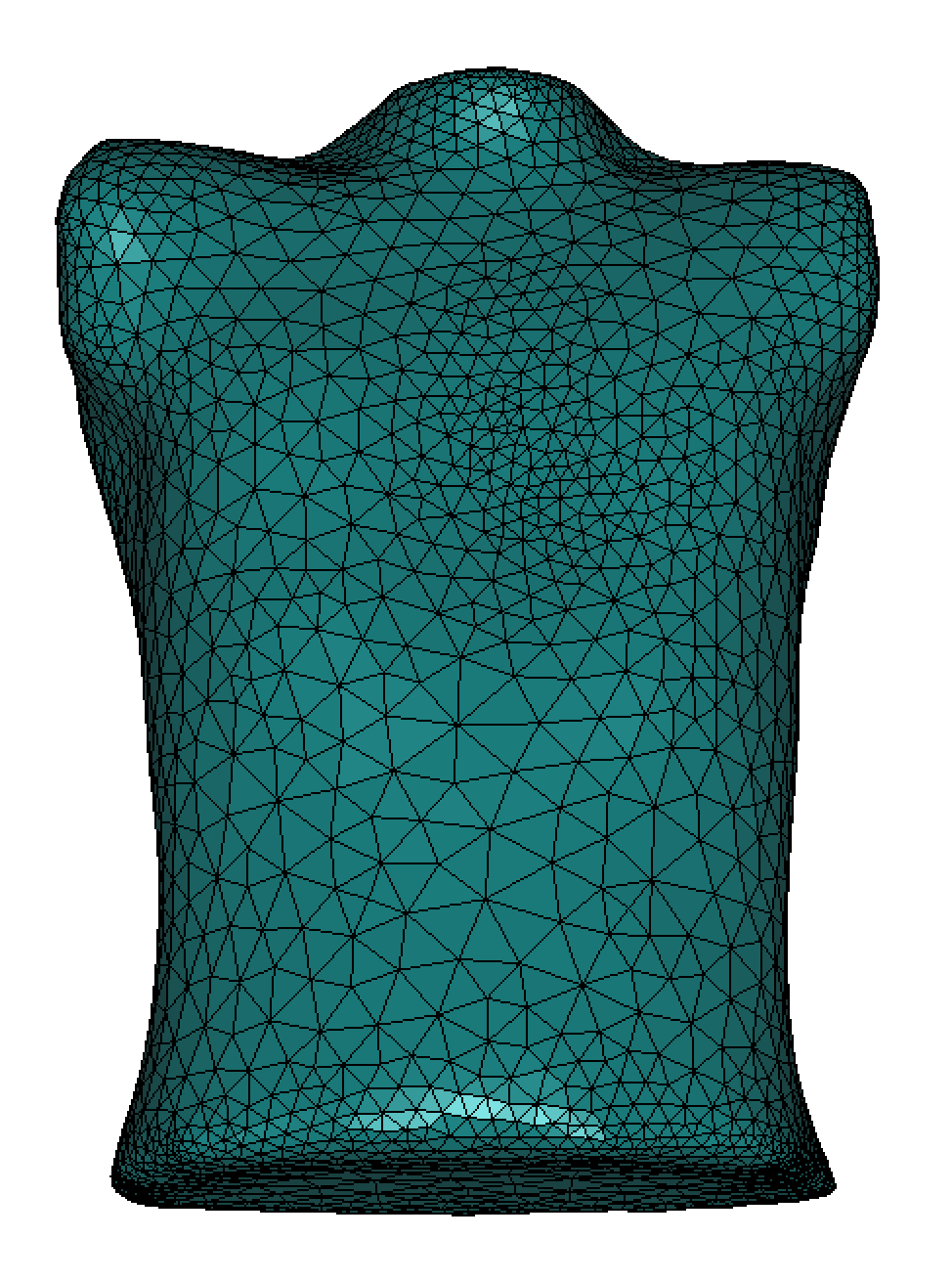}
        \caption{Bidomain forward body surface mesh}
    \end{subfigure}
    \hfill
    \begin{subfigure}{0.32\textwidth}
        \centering
        \includegraphics[width=0.5\textwidth]{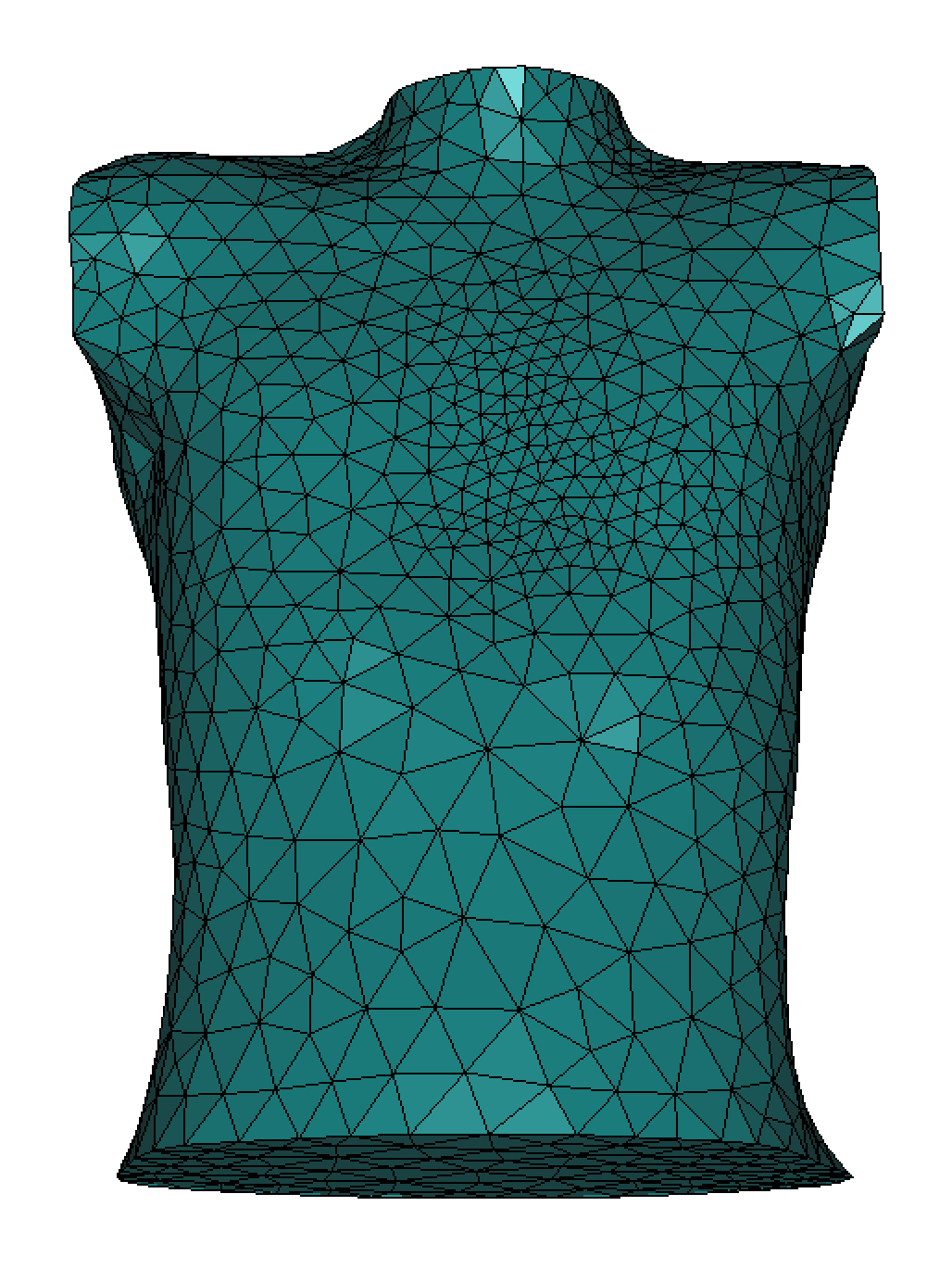}
        \caption{Volume inverse body surface mesh}
    \end{subfigure}
    \hfill
    \begin{subfigure}{0.32\textwidth}
        \centering
        \includegraphics[width=0.5\textwidth]{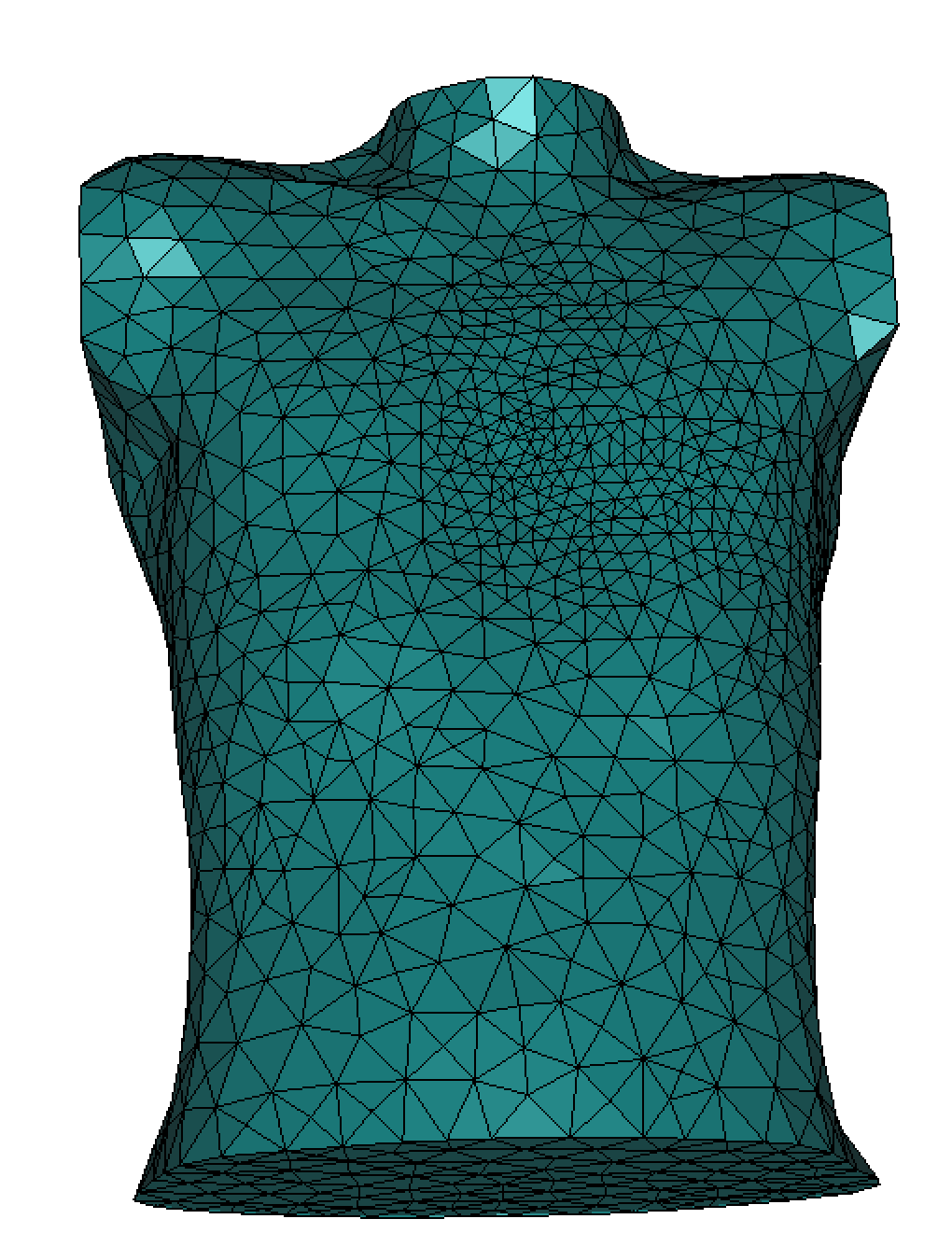}
        \caption{Surface inverse body surface mesh}
    \end{subfigure}
    \end{minipage}
    \caption{Meshes used for the in-silico study}
    \label{fig:meshes}
\end{figure} 
We performed two types of reconstructions: volume and surface reconstructions. For volume reconstructions, the forward mesh geometry was remeshed and coarsened with the \textsc{mmg} software~\cite{mmg}. This introduces geometry errors and avoids committing an inverse crime. The coarse volume mesh has only 3\,141 heart nodes and 1\,100 body surface nodes. For surface reconstructions, we used a closed epicardial mesh of the same heart geometry, with 17\,000 heart nodes and 1\,400 body surface nodes. The meshes are shown in Figure~\ref{fig:meshes}. Because of these geometry mismatches, the BSPM data and the BSPMs predicted by the forward model are not located at the same points. We therefore use an RBF interpolator to evaluate the potential between and around the available body surface nodes.

As detailed in Section~\ref{subsec:instant-likelihood}, the transfer matrix $A$ is computed with the static bidomain model~\eqref{bidomain} for volume reconstructions and with the epicardial model~\eqref{epi} for surface reconstructions. For the epicardial model, we set $\alpha = 0.1$ and $h = 0.7\,e$, where $e$ denotes the endo-epicardial thickness, following~\cite{lagracie2026epicardial}. Both models require conductivity values. For the volume transfer matrix, we use isotropic conductivity tensors, $\sigma_i = 1$, $\sigma_e = 3$ and $\sigma_T = 2$. For the epicardial transfer matrix, we use the same values, $\sigma_i = 1$, $\sigma_e = 3$ and $\sigma_T = 2$, together with $\sigma^n = 1.5$.

For earliest activation site localization, the geodesic distance metric $d$ is computed with an isotropic eikonal model on the heart mesh. We thus neglect fiber anisotropy and deliberately introduce a model mismatch in the anisotropic test cases. For line of block detection, the MCMC state includes three candidate metrics: the baseline isotropic distance $d_\text{iso}$, the metric $d_\textit{BlockRV}$ accounting for the \textit{BlockRV} scar, and the metric $d_\textit{BlockAPEX}$ accounting for the \textit{BlockAPEX} scar. The scars are included in the metrics by solving a heterogeneous eikonal equation in which the conduction velocity is reduced inside the scar region.

Table~\ref{tab:config} summarizes the parameters specific to the method. The template $V$ of Equation~\eqref{eq:transmembrane-voltage} is here the logistic sigmoid $V(s) = V_{\max} / \bigl(1 + e^{-s/w}\bigr)$, whose width $w$ sets the thickness of the transition between the rest and activated states. Some of these parameters must be adapted to the data. The simulated BSPMs are available every 1~ms, but only one snapshot out of four is kept, i.e.\ a time step of 4~ms. This reduces the computational cost without discarding much information, and lowers the temporal correlation of the modeling error, making the assumption of a noise independent across time steps more realistic. The radius standard deviation $\sigma_r$ depends on this time step, and is set from the order of magnitude of the front progression between two time steps, as empirically observed on the simulated data, with a generous margin. The observation standard deviation $\sigma_\text{obs}$ accounts for both the measurement noise and the forward modeling error, the latter being dominant, so that it cannot be deduced from the noise level alone. It is instead calibrated, without knowing the true signals, so that the sampler maintains an acceptance rate of about $30$\% for the center moves. Smaller values make the posterior too concentrated for the chain to move between configurations, so that $\sigma_\text{obs}$ also acts as a tempering parameter of the posterior. The burn-in length is chosen from the trace of the log-likelihood.

\begin{table}[hpbt]
\centering
\caption{Parameters of the method for the in-silico experiments, identical for volumetric and surface reconstructions}
\label{tab:config}
\small
\begin{tabular}{@{}ll@{}}
\toprule
Parameter & Value \\
\midrule
Total iterations / burn-in & $15\,000$ / $5\,000$ \\
Initial $L$ / $L_{\max}$ & $6$ / $6$ \\
Proposal width $\lambda_{\mathrm{mh}}$ & $10$ mm \\
Move probabilities & $p_\text{center} = 0.7$, $p_\text{birth} = p_\text{death} = p_\text{scale} = 0.1$ \\
Plateau amplitude $V_{\max}$ & initial value $1$, $\sigma_V = 0.1$, bounds $[0.01, 20]$ \\
\addlinespace
Repulsive prior & $\beta_{\mathrm{rep}} = 2$, $\tau_{\mathrm{rep}} = 15$ mm \\
Inactivity penalty & $r_{\min} = 15$ mm, $\gamma_{\mathrm{inact}} = 10$ \\
\addlinespace
Number of electrodes & $200$ \\
Sigmoid width $w$ & $1.4$ mm \\
UKF state model & $r_0 = 1$ mm, $P_0 = I_L$ mm$^2$, $\sigma_r = 10$ mm/step \\
UKF observation model & $\sigma_{\mathrm{obs}} = 0.01$ \\
UKF tuning parameters & $(\alpha_{\mathrm u}, \beta_{\mathrm u}, \kappa_{\mathrm u}) = (1, 2, 0)$ \\
SVD compression & $k = 20$ modes \\
\bottomrule
\end{tabular}
\end{table}

\subsubsection{Earliest activation sites localization}

\include{sections/simulated_results}

Figures~\ref{fig:pcenter-vol} and~\ref{fig:pcenter-surf} show the posterior probability distributions of the earliest activation site location for the in-silico test cases, for volumetric and surface reconstructions respectively. The colormap indicates the posterior probability of each location being an earliest activation site, and black circles mark the true stimulation sites.

\paragraph{Volumetric reconstructions.} In the isotropic case, which minimizes forward model errors, the true pacing site lies within, or at the boundary of, the posterior uncertainty region for all four test cases. In the anisotropic case, most of the model error comes from the imposed geodesic metric $d$. There, the posterior uncertainty region reaches the true pacing site for the LV, RV and APEX stimulations, but it misses the true site for the RVOT stimulation. We attribute this to the very low observability of the RVOT area from torso measurements, which suggests that this region needs stronger prior constraints for the earliest activation sites to be identified accurately. Even so, the region of probable stimulation sites stays close to the true RVOT pacing location.

\paragraph{Surface reconstructions.} Surface reconstructions add a further source of forward model inaccuracy (see~\cite{lagracie2026epicardial} for details on epicardial model errors). Despite this, their reconstruction quality is not significantly worse than that of the volumetric reconstructions. The epicardial pacing sites (APEX, LV, RV) are well identified in both the isotropic and anisotropic cases, although the regions of non-zero posterior probability are slightly more spread out than in the volumetric case, as expected. There is no noticeable difference between the isotropic and anisotropic cases. This may be because the epicardial approximation introduces model errors in both settings, so the isotropic case no longer benefits from a near-exact forward model. For RVOT pacing alone, the posterior probability region contains the true stimulation site. In the \textit{RVOT+APEX} case, however, the RVOT pacing site is again not accurately identified.

\subsubsection{Conduction line of block assessment} \label{subsec:block_assess}

We now assess the ability of the proposed method to evaluate the plausibility of a scar inducing an activation line of block. Table~\ref{tab:block} reports the output of the sampler: the posterior probability of each of the three candidate metrics, $d_\text{iso}$, $d_\textit{BlockRV}$ and $d_\textit{BlockAPEX}$, for the two block test cases, in both isotropic and anisotropic settings, and for both volumetric and surface reconstructions.

\begin{table}[hp]
\centering
\caption{Conduction-block assessment. The posterior probability of each
metric for the four test cases is given, with, in bold, the true configuration. The highlighted probability indicates the MAP configuration (Maxima A Posteriori).}
\label{tab:block}
\small
\begin{tabular}{@{}llccc@{}}
\toprule
Case & Mesh & $d_\text{iso}$ & $d_\textit{BlockRV}$ & $d_\textit{BlockAPEX}$ \\
\midrule
\multirow{2}{*}{\textit{BlockRV} isotropic}  & Vol. & 0.143 & \cellcolor{pink}{\textbf{0.799}} & 0.058 \\
                              & Surf. & 0.000 & \cellcolor{pink}{\textbf{1.000}} & 0.000 \\
\addlinespace
\multirow{2}{*}{\textit{BlockAPEX} isotropic}  & Vol. & 0.060 & 0.000 & \cellcolor{pink}{\textbf{0.940}} \\
                              & Surf. & 0.000 & 0.000 & \cellcolor{pink}{\textbf{1.000}} \\
\addlinespace
    \multirow{2}{*}{\textit{BlockRV} anisotropic} & Vol. & \cellcolor{pink}{0.994} & \textbf{0.000} & 0.006 \\
                              & Surf. & 0.000 & \cellcolor{pink}{\textbf{1.000}} & 0.000 \\
\addlinespace
\multirow{2}{*}{\textit{BlockAPEX} anisotropic} & Vol. & 0.000 & 0.000 & \cellcolor{pink}{\textbf{1.000}} \\
                              & Surf. & 0.004 & 0.000 & \cellcolor{pink}{\textbf{0.996}} \\
\bottomrule
\end{tabular}
\end{table}

The correct metric is identified in all test cases except the volumetric anisotropic \textit{BlockRV} case, so the method correctly detects the true lines of blocks. Even under strong forward modelling errors, it assigns a posterior probability above 80\% to the true scar metric in these cases. In the volumetric anisotropic \textit{BlockRV} case, however, the methode fails to identify the true scar: the maximum a posteriori (MAP) estimate is the isotropic metric, which corresponds to the absence of a scar. We have not yet found a satisfactory explanation for this failure, particularly since the surface reconstructions identify the correct scar with probability~$1$. One possible explanation is that, in this configuration, the error introduced by the geodesic approximation of anisotropic propagation can be partially compensated by the isotropic metric, making the two hypotheses hard to distinguish from torso measurements. This test case was also problematic in our previous work~\cite{lagracie2026particle}, although the MAP activation map did recover the true scar.

\subsection{Clinical and experimental data} 
\label{subsect:clinical_resualts}

\input{sections/invivo-methods}
\input{sections/invivo_results}

\section*{Discussion} \label{sec:discussion}
We proposed a reversible-jump Markov chain Monte Carlo approach for the non-invasive identification of candidate arrhythmogenic areas, namely the earliest activation sites of PVCs and scars responsible for conduction lines of block. Sampling is made tractable by a low-dimensional representation of the activation front, whose time-varying radii are marginalized with an unscented Kalman filter. Unlike in our previous particle filter \cite{lagracie2026particle}, the activation sites no longer follow an artificial dynamics, and their number is estimated from the data. The resulting posterior maps provide clinically relevant information to help clinicians plan ablation procedures by identifying candidate regions for the arrhythmia origin while providing an estimate of localization confidence, and by quantifying the likelihood that a line of block reflects a genuine scar.

In silico, the true pacing sites were recovered despite modeling errors, except for RVOT pacing, an area poorly observable from torso measurements. The correct scar metric was selected in seven of the eight configurations, although the number of test cases is too small to establish a definitive assessment of the method.

On in-vivo data, the method behaved differently depending on the location of the ectopy. For epicardial ectopies, the MCMC approach reduced the median localization error compared with a classical deterministic method, and, when the ectopic site was already correctly estimated, further constraining the sampler to a single center (MCMC+1stim) increased the proportion of well-localized ectopies. For endocardial and septal ectopies, which have a very low observability, no real improvement was observed, and the two variants behaved differently. The unconstrained MCMC reflected the poor knowledge of the earliest activation site through a large area of non-zero posterior probability, whereas MCMC+1stim produced smaller though sometimes misplaced high probability regions. In these cases, the high probability region was often aligned with the deterministic solution, indicating a systematic bias coming from the signal or, most probably, from errors in the geometry and position of the heart in the forward models, which can arise from respiration or heart contractions.

In the chosen likelihood model, the random variables were assumed Gaussian. Developing dedicated uncertainty models for geometry errors could help improve the reconstructions of endocardial ectopies, as well as the quantification of the associated uncertainty. In any case, keeping the MCMC method unconstrained reveals local maxima of the posterior probability that are not found by the deterministic output, and the spread of the high probability area indicates when the solution is not clear, which is valuable information for clinicians. This discussion comes back to a well-known observation in clinical ECGi: a compromise has to be found between constraining the space of solutions of the inverse problem and avoiding inexact, overly strong priors that can drive the solution towards the wrong maximum. 

In this context, the limitations of our method, namely the very simple activation model, the isotropic metric, and the almost nonexistent prior imposed on the velocity of the activation front or on the location of the stimulation sites, must be put in perspective with clinical reality, in which many physiological quantities, such as the patient's fiber orientation, tissue conductivities or actual heart position, are unknown. In that sense, our method remains robust to highly uncertain practical settings, even though improvements are needed to better account for physiological and practical uncertainties.

The scar assessment was restricted to a set of candidate metrics, which could be provided in practice by a fast deterministic reconstruction. However, it could only be validated in silico, on a reduced dataset, since no clinical scar-related data were available for this study. Further work should extend this validation to more configurations, with both in-silico and in-vivo data. 

On the algorithmic side, multi-start strategies or parallel tempering could also better account for the multimodality of the posterior distribution, by preventing the MCMC chain from remaining trapped in one mode. Since the MCMC algorithm runs in a few minutes on a laptop with 16~GB of RAM, including the precomputation of the geodesic metric, these strategies would remain affordable, even though they are more computationally intensive.

Finally, a low-dimensional parametrization of the fiber orientation, spanning several candidate distance metrics as done for scar assessment, could also help improve the challenging localization of endocardial and septal PVCs.

\section*{Acknowledgments}
The Auckland, Halifax and Bratislava datasets were obtained from the Experimental Data and Geometric Analysis Repository (EDGAR) \cite{EDGAR}, as made available for the 2026 Consortium for Electrocardiographic Imaging (CEI) data challenge \cite{2026dataChallenge}. The challenge proceedings paper (J.~A. Bergquist, Y.~S. Dogrusoz et al., \textit{2026 Consortium for Electrocardiographic Imaging Challenge: Multi Dataset Ventricular Ectopic Foci}) is in preparation. We thank the challenge organizers, as well as the groups who acquired and shared these data \cite{bear2015forward, halifax, bratislava1, bratislava2}.
LdM and EL received funding from the Deutsche Forschungsgemeinschaft (DFG, German Research Foundation), Grant number 314838170, GRK 2297 MathCoRe and the the European Regional Development Fund (ERDF) within the program Research and Innovation - Grant Number ZS/2023/12/182075 (Center for Dynamic Systems).
LB's research was funded in part by the French National Research Agency (ANR) under the project https://anr.fr/Projet-ANR-22-CE17-0023 and ANR-10-IAHU-04 LIRYC and the international Cardiovascular Research Partnership Awards in junction with the Fondation Lefoulon Delalande (VAMP-MD)

\section*{Declaration on the use of generative AI}
The authors used Claude (Anthropic) to assist with code optimization and implementation.
During the preparation of this manuscript, the authors used ChatGPT (OpenAI) to assist with refinement of scientific text, preparation of figure captions, and review of code used for data analysis and visualisation. Following the use of this tool, the authors reviewed and edited the content as necessary and take full responsibility for the accuracy, integrity and originality of the published work. The AI tool was not used to generate or interpret data.

\section*{Author Contributions}
All authors have made substantial intellectual contributions to the study conception, execution, and design of the work. All authors have read and approved the final manuscript.  
In addition, the following contributions occurred:  Conceptualization: LdM, EL, LB; MCMC Software development: LdM; 
Methodology: LdM, EL, LB; Formal analysis and investigation: LdM, EL, LB; 
Writing - original draft preparation, review and editing: LdM, EL, LB.

\section{Conflict of interest} The authors declare having no conflict of interest. 

{\printbibliography{}}

\end{document}

%% file: sections/introduction.tex
Catheter ablation of ventricular arrhythmias, such as premature ventricular contractions (PVCs) or scar-related ventricular tachycardia (VT), requires locating the site of origin of the arrhythmia, referred to as the ectopic focus in the case of PVCs. This origin can be identified from the electrical activation sequence of the heart, which coordinates the contraction of the cardiac cells. A non-invasive, pre-procedural region of interest estimate of its location can shorten the invasive electro-anatomical mapping needed to identify the pathological sites, and with it the overall ablation procedure, or even define the ablation target directly for non-invasive ablatio procedures. The precision required depends on the therapy: invasive radiofrequency lesions measure a few millimeters, while target volumes in non-invasive stereotactic arrhythmia radioablation (STAR) span several cubic centimeters.
Electrocardiographic imaging (ECGi) can provide such a non-invasive estimate by reconstructing the electrical activity of the heart from body surface potentials, recorded with torso vests of 68 to 255 electrodes. The activation sequence can then be derived from the reconstructed potentials, either on the heart surface or throughout the myocardial wall.

Classical reconstructions, however, provide a single deterministic estimate of the origin, and this estimate is fragile for two reasons. First, the inverse problem underlying ECGi is severely ill-posed. Electrical potentials are smoothed as they diffuse from the heart to the body surface, so that the ECGi Cauchy problem for the Laplace equation in the torso may have no solution and is severely unstable with respect to the data \cite{belgacem2007cauchy}. Depending on the formulation of the inverse problem (in the volume of the heart, or on its external surfaces only), the source may also not be uniquely determined by the data \cite{kalinin2023uniqueness}. Second, the forward model itself is uncertain, due to unknown biological parameters (position and conductivity of the surrounding organs, conductivity and organization of the heart fibers, \dots), heart-torso segmentation errors and respiration movements. Both the nature of the inverse problem and the model uncertainties may produce reconstruction artifacts that are hard to tell apart from genuine pathology. In particular, classical ECGi is known to produce artificial lines of block (discontinuities) in activation maps, which can be mistaken for scar-related conduction block \cite{Bear2019b,Duchateau2019,schuler2021reducing}. A clinically useful reconstruction should therefore indicate how far it can be trusted. It should tell how many activation sites are compatible with the data, where they may lie, and how large a region must be targeted to contain the true arrhythmogenic region. 

By recovering the posterior distribution of the cardiac electrical activity, treated as a hidden state, from prior knowledge and observed data, Bayesian methods can naturally integrate uncertainty from inexact modeling, measurement noise or unknown parameters.
In ECGi, they have mainly been used to compute a maximum a posteriori (MAP) estimate of the heart potentials at each time step under Gaussian priors and noise, the posterior covariance estimating the reconstruction error \cite{serinagaoglu2005bayesian,serinagaoglu2006improved}. Later works improved this framework by including forward model errors such as heart position or size \cite{aldemir2021compensation}, by studying the choice of the prior model \cite{ozkoc2021prior}, and evaluated it on experimental or clinical data \cite{dogrusoz2021electrocardiographic, ondrusova2024bayesian}. Bayesian approaches have also been used to localize the origin of ventricular activation \cite{zhou2018localization, zhou2019edl}. However, these methods remain static in time, and only the most probable solution is recovered. Bayesian filtering addresses part of this gap by following the whole activation sequence, the hidden state obeying a stochastic dynamical equation that can encode prior physical knowledge together with modeled uncertainty. In ECGi, filtering has mainly relied on Kalman filters, which assume a Gaussian posterior, exact for linear-Gaussian models and approximate for nonlinear ones. The unscented variant \cite{wan2000unscented} has been used to reconstruct myocardial transmembrane potentials \cite{wang2009physiological}, and the extended variant to estimate directly the 3D activation sequence \cite{liu2010noninvasive}. Although the Gaussian assumption may be overly restrictive, Kalman filtering remains computationally efficient, even for high-dimensional states such as the epicardial potential distribution or the transmural transmembrane voltage.

Monte Carlo methods, on the other hand, assume no specific shape for the posterior and can handle complex multimodal distributions, at a greater computational cost, since many samples of the whole dynamics must be simulated to approximate the posterior. In ECGi, Monte Carlo simulations of a source localization model done by sampling the errors on the measured potentials have been used to build probability and confidence maps of the source location of arrhythmias \cite{njeru2023quantifying}, and Markov chain Monte Carlo (MCMC) to estimate patient-specific tissue properties of a cardiac model from body surface and epicardial potential data, with a Gaussian process surrogate of the posterior reducing the number of costly simulations \cite{dhamala2018quantifying}. Closest to the present work, sampling-based methods have been used to personalize eikonal-based models. In \cite{camps2021inference}, the earliest activation sites and the conduction velocities are jointly inferred from the 12-lead ECG with a sequential Monte Carlo approximate Bayesian computation algorithm, and a similar approach was used to estimate the Purkinje network from the ECG \cite{alvarez2025probabilistic}. A review of these methods can be found in \cite{li2024solving}.

In a previous work \cite{lagracie2026particle}, a particle filter was combined with a low-dimensional representation of the electrical activation of the heart to compute probabilistic activation maps, assess conduction lines of block, and build pseudo-probability maps of the earliest activation sites, specifically suited for PVC source localization. In this representation, the activation front was defined as a union of geodesic balls of time-varying radius, centered on the earliest activation sites (called centers), for a metric suited to the heart geometry and computed with an isotropic or heterogeneous eikonal model. The main limitation of \cite{lagracie2026particle} lied in the introduction of an artificial and unphysiological dynamics for the centers. In the present work, we keep the same representation of the activation front, but overcome this limitation by estimating the number and the locations of the centers with an MCMC method.

For a given set of centers, the radii of the activation fronts are treated as a hidden state following a stochastic, time-varying propagation, which an unscented Kalman filter marginalizes to provide a deterministic approximation of the likelihood of the body surface potentials. This constitutes the main distinction from \cite{camps2021inference}, where the conduction velocities are sampled as static parameters and a model is simulated for each candidate. Since only the shape of the level sets of the geodesic metric matters, our method does not depend on the absolute conduction velocity, and the speed of propagation is an entirely probabilistic continuous variable, learned from the data and varying across time. This likelihood is embedded in a reversible-jump MCMC sampler, in which the centers may lie at any node of a volumetric or surface heart mesh. We thus impose no strong prior on the propagation or on the location of the centers. This absence of prior can be seen both as a strength and as a weakness as strong priors help counter the severe ill-posedness and lack of identifiability of the ECGi inverse problem, but may also degrade the reconstructions when real data, with many uncertainties, come into play.

Our approach makes it possible to form clinically relevant probabilistic indicators. The posterior distribution of the number and location of the centers yields probability regions for the true stimulation sites or PVC origin. Moreover, by adding to the MCMC state several candidate metrics on the heart, with and without scar, the posterior probability of each metric provides an assessment of the genuine presence of a scar forming a conduction line of block. In a clinical setting, the candidate scar locations could be obtained from a prior fast deterministic ECGi reconstruction of the activation maps.

The method is first evaluated on noisy simulated bidomain data, with isotropic or anisotropic conductivities and increasing levels of modeling error. Volume reconstructions only involve a geometrical error on the bidomain source model, due to the change of mesh between the simulated data and the inverse problem, while surface reconstructions, performed with the epicardial model of \cite{lagracie2026epicardial}, introduce additional modeling and amplitude errors. The synthetic setting also allows us to assess the detection of conduction lines of block, with candidate metrics incorporating or not a scar added to the MCMC state. A second set of experiments is performed on experimental and clinical data from the EDGAR platform made available for the 2026 ECGi consortium data challenge \cite{EDGAR,2026dataChallenge}, namely in-vivo porcine pacing data from Auckland \cite{bear2015forward}, patient pacing data from Halifax \cite{halifax}, and patient PVC data from Bratislava \cite{bratislava1, bratislava2}.

The paper is organized as follows. Section~\ref{sec:model} recalls the forward model of cardiac electrophysiology and the deterministic ECGi formulations. Section~\ref{sec:method} presents the filtering-based likelihood computation and the reversible-jump MCMC sampler. Section~\ref{sec:results} reports the numerical experiments on simulated, experimental and clinical data. We finish with a discussion on the limitations and perspectives of the approach and conclude.

%% file: sections/likelihood.tex
\section{Probabilistic identification of earliest activation sites and scars} \label{sec:method}
This section describes how the number and locations of the earliest activation sites, and the possible presence of a scar, are inferred from the body-surface potential maps (BSPMs). Because the inverse problem is ill-posed and the forward model is uncertain, several configurations of activation sites can explain the recorded BSPMs almost equally well. Rather than selecting a single one, we therefore aim at assigning a probability to each possible configuration, the \textit{posterior probability}, which combines how well the configuration explains the data (the \textit{likelihood}) with what is considered plausible before seeing the data (the \textit{prior}).

The method has two nested levels. At the inner level (Section~\ref{sec:likelihood}), a candidate configuration is fixed, i.e.\ the number and locations of the earliest activation sites and the presence or absence of a scar. How the activation then spreads from these sites, and in particular at which speed, remains unknown. A Bayesian filter accounts for all the propagation scenarios compatible with the data, and yields a score of how well the candidate configuration explains the whole BSPM sequence, namely its likelihood.

At the outer level (Section~\ref{sec:mcmc}), the number of possible configurations is far too large to score them all. Indeed, placing only three activation sites among the 3\,000 nodes of a typical heart mesh already gives about $4.5\times 10^{9}$ configurations. A Markov chain Monte Carlo algorithm is used instead \cite{hastings1970monte, metropolis1953equation, robert2004monte}. Starting from an arbitrary configuration, it repeatedly proposes a small modification, such as moving one activation site to a nearby node or adding a site. A modification that increases the posterior probability is always kept, and one that decreases it is kept only with a probability that shrinks as the decrease grows. After an initial transient, the configurations visited by the algorithm are distributed according to their posterior probability. For instance, the fraction of iterations in which a given mesh node hosts an activation site estimates the posterior probability of this node being an earliest activation site. The reversible-jump variant of MCMC used here allows the number of sites to change along the iterations, so that this number is itself estimated from the data.

\subsection{State-Space Likelihood Model for Earliest Activation Sites}\label{sec:likelihood}

\subsubsection{Instantaneous Likelihood Model}
\label{subsec:instant-likelihood}

\paragraph{Low dimensional representation of the activation}
In order to describe the complete activation sequence, we introduce,
for a given set of $L$ earliest activation sites $\mathbf{c} = (c_1, \dots, c_L)$ located at heart mesh nodes, hereafter called \textit{centers} because of this representation of the activation front,
a hidden variable $r_l(t) \ge 0$ for each center $c_l$. Following the
parametrization introduced in~\cite{lagracie2026particle}, $r_l(t)$
represents the radius at time $t$ of the activation front centered at $c_l$,
measured with respect to a geodesic distance $d(\cdot,\cdot)$ on the
heart geometry. This distance accounts for the shape of the heart, and can further incorporate heterogeneous tissue conductivity when this information is available. It could also incorporate fiber orientation through an anisotropic eikonal model, which is not done in this work. Given the radii $r(t) = (r_1(t), \dots, r_L(t))$, the activation front at time $t$ is then described as a union of geodesic balls centered on the earliest activation sites $c_1, \dots, c_L$.

\paragraph{Geodesic metric $d$}
The geodesic distance $d$ is computed by solving an isotropic, possibly heterogeneous, eikonal equation
on the heart mesh, as in \cite{lagracie2026particle}. When scar tissue is taken
into account, the conduction velocity is locally reduced in the scar region.
Note that only the shape of the level sets of $d$ matters in our model, and not
the absolute value of the conduction velocity. Indeed, the speed at which the
activation front propagates is described by the radii $r_l(t)$, which will be
estimated jointly with the earliest activation sites. The model is therefore
robust to an uncertain or unknown global value of the conduction velocity, and a basic speed of $1$ can be taken for the eikonal model outside the scar.

\paragraph{Transmembrane voltage model}
Given the geometric representation of the activation front as a union of geodesic balls introduced above, a transmembrane voltage distribution on the heart domain can be inferred, using a predefined transmembrane voltage template \cite{lagracie2026particle, lagracie2023comparison, grandits2021geasi}, as mentioned in Section \ref{sec:activation time based methods}. In this work, we use a logistic sigmoid function of the signed distance $r_l(t) - d(x, c_l)$, so that the transmembrane voltage $v$ is in a plateau activated state $V_{\max}$ inside the area delimited by the activation front, and in rest state $0$ outside, with a smooth and fast transition between both states, centered on the activation front. More generally, we denote the template by $V: \mathbb{R} \to [0, V_{\max}]$, a non-decreasing function with $V(-\infty) = 0$ and
$V(+\infty) = V_{\max}$. Given the state $r(t)$ and the fixed centers $\mathbf{c}$, the transmembrane voltage at a heart mesh node $x$ is then obtained as
\begin{equation}
  \label{eq:transmembrane-voltage}
  v_{r(t)}(x) = \max_{l = 1, \dots, L} V\bigl(r_l(t) - d(x, c_l)\bigr).
\end{equation}
Both $V_{\max}$ and the metric $d$ can be inferred together with the centers (Section~\ref{sec:mcmc}). To lighten notation, the dependence on them is kept implicit in this section.

\paragraph{Forward-based instantaneous likelihood}
The \textit{observation equation} relating the hidden state to $\mathbf{y}(t) \in \mathbb R^{N_{TT}}$, the BSPM at time $t$ on the $N_{TT}$ body-surface nodes, for $t = 1, \dots, T$ spanning the QRS (activation) window, is given by the transfer matrix $A \in \mathbb{R}^{N_{TT} \times N_H}$, $N_H$ being the number of heart mesh nodes, mapping the transmembrane
voltage to the BSPM data, together with an additive stochastic term $\varepsilon(t)$ standing for the model uncertainty and measurement noise at time $t$:
\begin{equation}
  \label{eq:observation-model}
  \mathbf{y}(t) = A\, v_{r(t)} + \varepsilon(t).
\end{equation}
Depending on the available heart mesh, the transfer matrix $A$ is the discrete solution operator of the static bidomain model \eqref{bidomain}
for a volume heart mesh, or of the epicardial model 
\begin{equation}
  \begin{aligned}
    \operatorname{div}_s \left( h (\sigma_i + \sigma_e) \nabla_s \bar{u} \right)
    - \sigma_T \nabla u \cdot n
    & = - \operatorname{div}_s \left( h \, \sigma_i \nabla_s v \right)
    && \text{in } \Gamma_H, \\
    -\operatorname{div} \left( \sigma_T \nabla u \right) &= 0 && \text{in } \Omega_T, \\
    \sigma^n \frac{u - \bar{u} }{\alpha h} & = - \sigma_T \nabla u \cdot n
    && \text{on } \Gamma_H,
  \end{aligned}
  \label{epi}
\end{equation}
in case of a surface mesh of the heart, where $h(x)$ stands for a portion of the heart thickness, and $\alpha$ is a flux parameter, $\sigma^n$ is the conductivity value in the normal direction to the epicardial surface and $\bar{u}$ is an effective electrical potential within the $h$ thickness (see more details in \cite{lagracie2026epicardial}).

Assuming $\varepsilon(t)$ to be a centered Gaussian with covariance
$\sigma_{\mathrm{obs}}^2 I$, independent across time steps, Equation~\eqref{eq:observation-model}
yields, for a fixed $r(t)$, an instantaneous Gaussian likelihood
\begin{equation}
  \label{eq:instant-likelihood}
  p\bigl(\mathbf{y}(t) \mid r(t), \mathbf{c}\bigr)
  = \mathcal{N}\bigl(\mathbf{y}(t);\; A\, v_{r(t)},\; \sigma_{\mathrm{obs}}^2 I\bigr).
\end{equation}
Although Equation~\eqref{eq:instant-likelihood} gives the likelihood in closed form, it is conditioned on the
instantaneous state $r(t)$, which is unknown. The next subsection addresses this by introducing a model for the evolution of $r(t)$, and marginalizing over the full trajectory $r_{0:T}$.

\subsubsection{Marginal Likelihood via Bayesian Filtering}
\label{sec:ukf}

\paragraph{State-space formulation}
To obtain a complete state-space model, we supplement the
\textit{observation equation}~\eqref{eq:observation-model} with a
\textit{state equation} describing the evolution of the radii
between two time steps. As in~\cite{lagracie2026particle}, we describe the radii as evolving according to a random walk between consecutive observations, truncated so that the radii remain nonnegative:
\begin{equation}
  \label{eq:state-eq}
  r(t+1) = \max\bigl(r(t) + \eta(t), 0\bigr), \qquad \eta(t) \sim \mathcal{N}(0, \sigma_r^2 I),
\end{equation}
where the maximum is taken componentwise and $\eta(t)$ is independent of $\varepsilon(t)$. This is a deliberately generic choice. A more informed state
equation could be considered instead, for instance by adding a
constant drift term to account for the physiologically expected
growth of the activation front.

Equations~\eqref{eq:observation-model} and~\eqref{eq:state-eq}, initialized with $r(0) \sim \mathcal N(r_0, P_0)$, form a nonlinear state-space model with hidden state $r(t) \in \mathbb R_+^L$ and observation $\mathbf y(t) \in \mathbb R^{N_{TT}}$. We denote by $g_{\mathbf c}(r) = A\, v_r$ its observation function, the subscript recalling that $v_r$, given by Equation~\eqref{eq:transmembrane-voltage}, depends on the centers.

\paragraph{From the state-space model to the likelihood}
The marginal likelihood of the BSPMs with respect to the centers
$\mathbf{c}$ admits the following time decomposition:
\begin{equation}
  \label{eq:telescoping}
  p(\mathbf{y}_{1:T} \mid \mathbf{c})
  = p\bigl(\mathbf{y}(1) \mid \mathbf{c}\bigr)
    \prod_{t=2}^{T} p\bigl(\mathbf{y}(t) \mid \mathbf{y}_{1{:}t-1}, \mathbf{c}\bigr),
\end{equation}
where $\mathbf y_{1:t} = (\mathbf y(1), \dots, \mathbf y(t))$.
By the law of total probability applied to the state-space
model, each conditional density in~\eqref{eq:telescoping} admits the
exact representation
\begin{equation}
  \label{eq:exact-predictive}
  p\bigl(\mathbf{y}(t) \mid \mathbf{y}_{1{:}t-1}, \mathbf{c}\bigr)
  = \int p\bigl(\mathbf{y}(t) \mid r(t), \mathbf c\bigr)\,
    p\bigl(r(t) \mid \mathbf{y}_{1{:}t-1}, \mathbf{c}\bigr)\, dr(t),
\end{equation}
where $p\bigl(r(t) \mid \mathbf{y}_{1{:}t-1}, \mathbf{c}\bigr)$ is the
predictive distribution of the hidden state obtained from the state
equation and the filtering distribution at time $t-1$. Had the observation function $g_{\mathbf c}$ been linear
and the state equation of Equation~\eqref{eq:state-eq}
not been truncated at zero, both this predictive distribution and the resulting
integral would remain Gaussian at every time step, with mean
$\hat{\mathbf{y}}(t) = \mathbb{E}\bigl[\mathbf{y}(t) \mid \mathbf{y}_{1{:}t-1}, \mathbf c\bigr]$ and
covariance $S(t) = \mathrm{Var}\bigl[\mathbf{y}(t) \mid \mathbf{y}_{1:t-1}, \mathbf c\bigr]$, so
that
\begin{equation}
  \label{eq:conditional_density}
  p\bigl(\mathbf{y}(t) \mid \mathbf{y}_{1{:}t-1}, \mathbf{c}\bigr)
  = \frac{\exp\left(-\dfrac{1}{2}
    \bigl[\mathbf{y}(t) - \hat{\mathbf{y}}(t)\bigr]^\top S(t)^{-1} \bigl[\mathbf{y}(t) - \hat{\mathbf{y}}(t)\bigr]\right)}
    {\sqrt{(2\pi)^{N_{TT}} \lvert S(t) \rvert}}.
\end{equation}
The Kalman filter~\cite{kalman1960new} exploits this
linear-Gaussian structure to compute $\hat{\mathbf{y}}(t)$ and $S(t)$
exactly, at a cost only linear in the number of time steps $T$.

Because $g_{\mathbf c}$ is nonlinear in our setting, this integral has
no closed form in general, and a substitute for the Kalman filter is
required to approximate it. The following paragraphs discuss such a
substitute and motivate our choice of the unscented Kalman filter.

\paragraph{Choice of a nonlinear filter}
Given this nonlinearity, a natural candidate is the Extended Kalman
Filter (EKF)~\cite{EkF}, which linearizes $g_{\mathbf c}$ around the current
state estimate via its Jacobian. This approach is, however,
ill-suited to our setting. Indeed, beyond the nonlinearity of the activation profile $V$ itself, the $\max$ operator in Equation~\eqref{eq:transmembrane-voltage} makes $g_{\mathbf c}$ non-differentiable at the boundary where two centers compete for the activation of a given node. There, the Jacobian of $g_{\mathbf c}$ jumps from the profile of one competing center to that of the other, and the EKF's linear approximation degrades precisely in the region of state space that is most informative for distinguishing between nearby center configurations.

We therefore instead adopt an Unscented Kalman Filter
(UKF)~\cite{julier1997unscented}, which never forms or
approximates a Jacobian, captures the nonlinearity of $g_{\mathbf c}$ up to second order, and  remains well-defined across
the non-smooth boundaries where the maximizing center switches. It
does so by approximating the predictive integral of
Equation~\eqref{eq:exact-predictive} through a small set of $2L+1$
deterministic points, $L$ being the dimension of the state, chosen to match the mean and covariance of the
current state estimate and propagated through the exact nonlinear
observation function $g_{\mathbf c}$. These propagated images are then
recombined into a weighted mean $\hat{\mathbf y}(t)$ and covariance $S(t)$.
Plugging these into the same closed-form expression as in the linear
case yields an approximation
$\tilde{p}\bigl(\mathbf y(t) \mid \mathbf y_{1:t-1}, \mathbf{c}\bigr)$ to the true
predictive density of Equation~\eqref{eq:exact-predictive}, followed
by a Kalman-type update of the state estimate.

Writing $\lambda_{\mathrm u} = \alpha_{\mathrm u}^2(L+\kappa_{\mathrm u}) - L$ and $\gamma_{\mathrm u} = L + \lambda_{\mathrm u}$, where $\alpha_{\mathrm u}$, $\beta_{\mathrm u}$ and $\kappa_{\mathrm u}$ are the usual UKF tuning parameters~\cite{julier1997unscented}, the sigma point weights are $W_m^{(0)} = \lambda_{\mathrm u}/\gamma_{\mathrm u}$, $W_c^{(0)} = \lambda_{\mathrm u}/\gamma_{\mathrm u} + (1-\alpha_{\mathrm u}^2+\beta_{\mathrm u})$, and $W_m^{(i)} = W_c^{(i)} = 1/(2\gamma_{\mathrm u})$ for $i \ge 1$. In Algorithm~\ref{alg:ukf-loglik}, $(\sqrt{M})_i$ denotes the $i$-th column of the lower Cholesky factor of a symmetric positive definite matrix $M$.

Algorithm~\ref{alg:ukf-loglik} summarizes how the marginal
log-likelihood is evaluated for a given configuration $\mathbf{c}$.

\begin{algorithm}[h]
\caption{Marginal log-likelihood $\log \tilde{p}(\mathbf{y}_{1:T} \mid \mathbf{c})$ via UKF}
\label{alg:ukf-loglik}
\begin{algorithmic}[1]
\State Initialize $\hat r_0 \gets r_0$, $\ell \gets 0$ (with $r_0$, $P_0$ given)
\For{$t = 1$ to $T$}
    \Statex \textit{Predict the state (untruncated Eq.~\eqref{eq:state-eq}):}
    \State $r_t^- \gets \hat r_{t-1}$, \quad $P_t^- \gets P_{t-1} + \sigma_r^2 I$
    \Statex \textit{Form sigma points around the predicted state:}
    \State $\chi^{(0)} \gets r_t^-$, ~$\chi^{(i)} \gets r_t^- + \bigl(\sqrt{\gamma_{\mathrm u}\,P_t^-}\bigr)_i$,
    ~$\chi^{(L+i)} \gets r_t^- - \bigl(\sqrt{\gamma_{\mathrm u}\,P_t^-}\bigr)_i$, ~ $i = 1,\dots,L$
    \Statex \textit{Propagate each sigma point through the exact forward model (Eq.~\eqref{eq:transmembrane-voltage}):}
    \State $Z^{(i)} \gets g_{\mathbf c}\bigl(\chi^{(i)}\bigr) = A\, v_{\chi^{(i)}}$, \quad $i = 0,\dots,2L$
    \Statex \textit{Recombine into the predictive mean and covariances:}
    \State $\hat{\mathbf y}(t) \gets \sum_{i=0}^{2L} W_m^{(i)} Z^{(i)}$
    \State $S(t) \gets \sum_{i=0}^{2L} W_c^{(i)} \bigl(Z^{(i)}-\hat{\mathbf y}(t)\bigr)\bigl(Z^{(i)}-\hat{\mathbf y}(t)\bigr)^\top + \sigma_{\mathrm{obs}}^2 I$
    \State $P_{xy}(t) \gets \sum_{i=0}^{2L} W_c^{(i)} \bigl(\chi^{(i)}-r_t^-\bigr)\bigl(Z^{(i)}-\hat{\mathbf y}(t)\bigr)^\top$
    \Statex \textit{Accumulate the log-likelihood contribution (Eq.~\eqref{eq:conditional_density}):}
    \State $\nu(t) \gets \mathbf y(t) - \hat{\mathbf y}(t)$
    \State $\ell \gets \ell - \dfrac{1}{2}\bigl(\nu(t)^\top S(t)^{-1} \nu(t) + \log\lvert S(t)\rvert + N_{TT}\log(2\pi)\bigr)$
    \Statex \textit{Update the state estimate (Kalman gain, then projection onto $\mathbb R_+^L$):}
    \State $K(t) \gets P_{xy}(t)\, S(t)^{-1}$
    \State $\hat r_t \gets \max\bigl(r_t^- + K(t)\nu(t),\, 0\bigr)$
    \State $P_t \gets P_t^- - K(t)\, S(t)\, K(t)^\top$
\EndFor
\State \Return $\ell = \log \tilde{p}(\mathbf{y}_{1:T} \mid \mathbf{c})$ (Eq.~\eqref{eq:telescoping})
\end{algorithmic}
\end{algorithm}

%% file: sections/mcmc.tex
%

\subsection{Inference of Earliest Activation Sites via Reversible-Jump MCMC}
\label{sec:mcmc}

Section~\ref{sec:likelihood} provides, for a fixed configuration of centers $\mathbf c$, an approximation $\tilde{p}\bigl(\mathbf{y}_{1:T} \mid \mathbf{c}, V_{\max}\bigr)$ of the likelihood of the observed BSPMs, computed via Algorithm~\ref{alg:ukf-loglik}. Evaluating it for every configuration of $L$ centers among the $N_H$ heart mesh nodes would require $\binom{N_H}{L}$ evaluations, a number that grows combinatorially with $L$ and quickly becomes intractable even for the small values considered here ($L \le L_{\max}$, typically $L_{\max} \le 6$, out of $N_H$ in the thousands). We therefore explore the configurations with an MCMC sampler, which visits high-probability configurations preferentially without ever enumerating them, and recovers the complete posterior distribution rather than only its maximum, thus providing a principled assessment of the confidence in the localization. It also allows prior information on the center locations to be incorporated when available.

In~\cite{lagracie2026particle}, a posterior distribution over the earliest activation sites was sought with a particle filter, in which the activation sites were treated as random variables evolving in time under an artificial dynamics, and estimation relied on additional smoothing tricks to mitigate particle degeneracy. The MCMC sampler instead naturally handles components of the state that remain constant across the observation window. Moreover, unlike in~\cite{lagracie2026particle}, the number of activation sites $L$ is estimated directly from the data, rather than by fixing an upper bound and letting overcounted centers become inactive. This implies that the dimension of the state changes across MCMC iterations. We handle this with a reversible-jump MCMC (RJMCMC) sampler~\cite{green1995}, which extends Metropolis--Hastings to trans-dimensional proposals: alongside moves that update the state at fixed $L$, the sampler can also propose to add (\emph{birth}) or remove (\emph{death}) a center. Such moves usually require a Jacobian term correcting for the change of dimension. Here, this term is trivial: adding a center is just the identity map $(\mathbf{c}, u) \mapsto \mathbf{c} \cup \{u\}$ on the new location $u$, centers are discrete mesh nodes rather than continuous coordinates, and the radius of each center is marginalized by the filter of Section~\ref{sec:likelihood} rather than proposed by the sampler. No continuous parameter is added or removed by a birth or death move, and the correction reduces to a simple combinatorial count of available locations, derived in Section~\ref{subsec:moves}.

Besides the activation sites $\mathbf{c}$, other useful time-independent parameters can be added to the state of the sampler when they are not known precisely enough to be fixed in advance. In this paper, we include for instance $V_{\max}$, as well as a choice among a finite set of candidate geodesic metrics $d$ on the heart. Each candidate metric encodes a different hypothesis on the propagation, so that the sampler can select the one that best explains the data. In Section~\ref{subsec:block_assess} for instance, the candidates differ by the presence and location of a scar, but they could also encode different fiber orientations for example.

At each iteration, the sampler proposes one of five move types:
\begin{itemize}
  \item \textbf{Center move} (probability $p_{\mathrm{center}}$):
    pick one of the $L$ existing centers uniformly at random, and
    propose to relocate it to a new node $c'$, drawn among the
    currently unoccupied nodes with probability proportional to
    $\exp\bigl(-d(c,c')^2 / (2\lambda_{\mathrm{mh}}^2)\bigr)$, where
    $d(\cdot,\cdot)$ is the geodesic distance and $\lambda_{\mathrm{mh}}$
    controls the spatial reach of the proposal;
  \item \textbf{Birth move} (probability $p_{\mathrm{birth}}$): add a
    new center at a node drawn uniformly among the $N_H - L$ nodes
    not already occupied;
  \item \textbf{Death move} (probability $p_{\mathrm{death}}$):
    remove one of the $L$ existing centers, chosen uniformly;
  \item \textbf{Scale move} (probability $p_{\mathrm{scale}}$):
    propose a new value $V_{\max}' = V_{\max} + \sigma_V \xi$,
    $\xi \sim \mathcal{N}(0,1)$;
    \item \textbf{Metric move} (probability $p_{\mathrm{metric}}$): propose a new metric $d'$ drawn uniformly among the other candidate metrics.
\end{itemize}
Birth and death moves are disabled, respectively, at $L = L_{\max}$
and $L = 1$, keeping the chain within $\{1, \dots, L_{\max}\}$.

\subsubsection{Prior and Regularization Terms}
\label{subsec:prior}

\paragraph{Uniform prior on the number and location of centers}
We consider a uniform prior on the number of centers,
$p(L) = 1/L_{\max}$ for $L \in \{1, \dots, L_{\max}\}$, and, given
$L$, a uniform prior over which $L$ nodes are chosen,
$p(\mathbf{c} \mid L) = \binom{N_H}{L}^{-1}$.

\paragraph{Repulsive prior}
To discourage the sampler from placing two centers close enough to
be practically indistinguishable given the spatial resolution of the
forward model, we further introduce a Strauss-type repulsive prior,
\begin{equation}
  \label{eq:repulsive-prior}
  \log p_{\mathrm{rep}}(\mathbf{c})
  = -\beta_{\mathrm{rep}} \sum_{i < j} \exp\left(-\frac{d(c_i, c_j)^2}{\tau_{\mathrm{rep}}^2}\right),
\end{equation}
where $\beta_{\mathrm{rep}} > 0$ controls the strength of the
repulsion and $\tau_{\mathrm{rep}}$ its spatial range.

\paragraph{Inactivity penalty}
In addition to the priors above, we penalize configurations in which
a center's estimated radius remains below a threshold
$r_{\mathrm{min}}$ at the end of the observation window, indicating
that this center is not, in practice, explaining any part of the
observed activation:
\begin{equation}
  \label{eq:inactivity-penalty}
  \log p_{\mathrm{inact}}(\mathbf{c})
  = -\gamma_{\mathrm{inact}} \sum_{l=1}^{L} \mathbf{1}\bigl[r_l(T_f) < r_{\mathrm{min}}\bigr],
\end{equation}
evaluated at the filtered radius estimate $r_l(T)$ returned by the
filter of Section~\ref{sec:likelihood} at the final time step. 

We emphasize that this term is not part of the generative likelihood
$\tilde{p}\bigl(\mathbf{y}_{1:T}\mid\mathbf{c},V_{\max}\bigr)$.
Unlike the repulsive prior, it also does not constitute a prior on
$\mathbf{c}$ in the strict Bayesian sense, since the filtered radius
$r_l(T)$ depends on the observed data. We therefore interpret it as
an additional regularization term in the MCMC target, introduced to
discourage configurations containing centers that contribute little
explanatory power. 

The MCMC target thus combines four ingredients: the UKF-based
likelihood, the uniform base prior on $L$ and center configurations,
the repulsive prior, and the
inactivity regularization term. For brevity, we group the last
two into a single factor
\begin{equation}
  \label{eq:pconfig}
  p_{\mathrm{config}}(\mathbf{c}) = p_{\mathrm{rep}}(\mathbf{c})\, p_{\mathrm{inact}}(\mathbf{c}).
\end{equation}

\subsubsection{Acceptance Ratios}
\label{subsec:moves}

Each proposed move from the current state $x = (L, \mathbf c, V_{\max}, d)$ to a candidate state $x'$, drawn from a proposal distribution $q(x' \mid x)$, is accepted with probability $\min(1, \alpha)$, following the standard Metropolis--Hastings rule, where
\begin{equation}
  \label{eq:mh-ratio}
  \alpha = \frac{\pi(x')\, q(x \mid x')}{\pi(x)\, q(x' \mid x)}
\end{equation}
and $\pi$ denotes the MCMC target, i.e.\ the product of the priors, of the regularization term $p_{\mathrm{inact}}$ and of the likelihood $\tilde p(\mathbf y_{1:T} \mid \mathbf c, V_{\max}, d)$. Otherwise, the chain remains at $x$. The following paragraphs give $\alpha$ for each move type.

\paragraph{Center move}
The distance-weighted proposal kernel of the center move is
symmetric under exchange of the current and proposed locations,
since it depends on the two nodes only through the (symmetric)
geodesic distance between them. Because this move leaves $L$
unchanged, the uniform base measure $p(L)\, p(\mathbf{c} \mid L)$ is
identical for $\mathbf{c}$ and $\mathbf{c}'$ and cancels exactly, so
the acceptance ratio reduces to the likelihood difference and the
$p_{\mathrm{config}}$ difference alone,
\begin{equation}
  \log \alpha_{\mathrm{center}}
  = \log \tilde{p}\bigl(\mathbf{y}_{1:T} \mid \mathbf{c}', V_{\max}\bigr)
  - \log \tilde{p}\bigl(\mathbf{y}_{1:T} \mid \mathbf{c}, V_{\max}\bigr)
  + \log p_{\mathrm{config}}(\mathbf{c}') - \log p_{\mathrm{config}}(\mathbf{c}).
\end{equation}

\paragraph{Birth and death moves}
Consider a birth move from $L$ to $L+1$ centers, with
$p_{\mathrm{birth}} = p_{\mathrm{death}}$. The Metropolis--Hastings
acceptance ratio for this move is
\begin{equation}
  \label{eq:birth-ratio}
  \alpha_{\mathrm{birth}}
  = \frac{p(L+1)\, p(\mathbf{c}' \mid L+1)}{p(L)\, p(\mathbf{c} \mid L)}
    \times \frac{p_{\mathrm{config}}(\mathbf{c}')}{p_{\mathrm{config}}(\mathbf{c})}
    \times \frac{q(\mathbf{c} \mid \mathbf{c}')}{q(\mathbf{c}' \mid \mathbf{c})}
    \times \frac{\tilde{p}\bigl(\mathbf{y}_{1:T} \mid \mathbf{c}', V_{\max}\bigr)}{\tilde{p}\bigl(\mathbf{y}_{1:T} \mid \mathbf{c}, V_{\max}\bigr)}.
\end{equation}
The forward proposal draws uniformly among the $N_H-L$ free nodes
and the reverse (death) proposal draws uniformly among the $L+1$
centers of $\mathbf{c}'$, giving a proposal ratio
\[
  \frac{q(\mathbf{c} \mid \mathbf{c}')}{q(\mathbf{c}' \mid \mathbf{c})}
  = \frac{1/(L+1)}{1/(N_H-L)}
  = \frac{N_H-L}{L+1},
\]
while the uniform prior over configurations gives
\[
  \frac{p(L+1)\, p(\mathbf{c}' \mid L+1)}{p(L)\, p(\mathbf{c} \mid L)}
  = \frac{\binom{N_H}{L+1}^{-1}}{\binom{N_H}{L}^{-1}}
  = \frac{L+1}{N_H - L}.
\]
These two factors are exact inverses of one another and cancel,
leaving
\begin{equation}
  \label{eq:birth-ratio-final}
  \alpha_{\mathrm{birth}}
  = \frac{\tilde{p}\bigl(\mathbf{y}_{1:T} \mid \mathbf{c}', V_{\max}\bigr)}{\tilde{p}\bigl(\mathbf{y}_{1:T} \mid \mathbf{c}, V_{\max}\bigr)}
    \times \frac{p_{\mathrm{config}}(\mathbf{c}')}{p_{\mathrm{config}}(\mathbf{c})},
\end{equation}
with no residual dependence on $L$ or $N_H$, and its mirror image
for the death move.

\paragraph{Scale move}
The proposal for $V_{\max}$ is a symmetric Gaussian random walk, so
that
\begin{equation}
  \log \alpha_{\mathrm{scale}}
  = \log \tilde{p}\bigl(\mathbf{y}_{1:T} \mid \mathbf{c}, V_{\max}'\bigr)
  - \log \tilde{p}\bigl(\mathbf{y}_{1:T} \mid \mathbf{c}, V_{\max}\bigr),
\end{equation}
with proposals outside a fixed admissible range $[V_{\max}^{\min},
V_{\max}^{\max}]$ rejected outright. 

\paragraph{Metric move} The new metric $d'$ is drawn uniformly among the $N_d - 1$ candidate metrics other than the current one, $N_d$ being the number of candidate metrics. This proposal is symmetric, and with a uniform prior over the candidate metrics, both the proposal and prior ratios cancel. The metric however enters the repulsive prior~\eqref{eq:repulsive-prior} and, through the filter, the final radii used in the inactivity penalty, so that
\begin{equation}
  \label{eq:alpha-metric}
  \log \alpha_{\mathrm{metric}}
  = \log \tilde p\bigl(\mathbf y_{1:T} \mid \mathbf c, V_{\max}, d'\bigr)
  - \log \tilde p\bigl(\mathbf y_{1:T} \mid \mathbf c, V_{\max}, d\bigr)
  + \log p_{\mathrm{config}}(\mathbf c; d') - \log p_{\mathrm{config}}(\mathbf c; d).
\end{equation}

\subsubsection{Computational Considerations}

Evaluating $\tilde{p}\bigl(\mathbf{y}_{1:T} \mid \mathbf{c},
V_{\max}\bigr)$ once per proposed move, tens of thousands of times
over the course of the chain, makes the per-evaluation cost of the
filter in Section~\ref{sec:likelihood} the main computational
bottleneck of the sampler. We reduce this cost by projecting the
observation space onto its $k$ leading left singular vectors,
obtained from a truncated singular value decomposition of the
(column-centered) transfer matrix $A$, retaining $k \ll N_{TT}$
modes that capture the large majority of the signal's variance. Both
the observations and the model's predicted BSPMs are projected
identically onto this reduced basis before being compared, so that
the filter of Section~\ref{sec:likelihood} operates unchanged, with
$N_{TT}$ replaced by $k$ throughout.
Algorithm~\ref{alg:rjmcmc} summarizes the full reversible-jump MCMC
sampler, using the log-likelihood $\ell(\mathbf{c}, V_{\max})
= \log \tilde{p}\bigl(\mathbf{y}_{1:T} \mid \mathbf{c}, V_{\max}\bigr)$
computed by Algorithm~\ref{alg:ukf-loglik}.

\begin{algorithm}[hp]
\caption{Reversible-jump MCMC for activation site localization}
\label{alg:rjmcmc}
\begin{algorithmic}[1]
\State Initialize $L \gets L_{\mathrm{init}}$, $\mathbf{c}$ (random),
    $V_{\max} \gets V_{\max}^{\mathrm{init}}$
\State $\ell_{\mathrm{cur}} \gets \ell(\mathbf{c}, V_{\max})$
\For{$n = 1$ to $N_{\mathrm{iter}}$}
    \State Draw move $\in \{\text{center}, \text{birth}, \text{death}, \text{scale}\}$
        with probabilities $p_{\mathrm{center}}, p_{\mathrm{birth}}, p_{\mathrm{death}}, p_{\mathrm{scale}}$
    \Statex \textit{Center move (relocate one existing center):}
    \If{move $=$ center}
        \State Pick $l$ uniformly in $\{1,\dots,L\}$; propose $c_l'$ from the
            distance-weighted kernel
        \State $\ell_{\mathrm{prop}} \gets \ell(\mathbf{c}', V_{\max})$
        \State $\log \alpha \gets \ell_{\mathrm{prop}} - \ell_{\mathrm{cur}}
            + \log p_{\mathrm{config}}(\mathbf{c}') - \log p_{\mathrm{config}}(\mathbf{c})$
    \Statex \textit{Birth move (add a center, if $L < L_{\max}$):}
    \ElsIf{move $=$ birth}
        \State Draw new node $c_{new}$ uniformly among the $N_H-L$ free nodes;
            $\mathbf{c}' \gets \mathbf{c} \cup \{c_{new}\}$
        \State $\ell_{\mathrm{prop}} \gets \ell(\mathbf{c}', V_{\max})$
        \State $\log \alpha \gets \ell_{\mathrm{prop}} - \ell_{\mathrm{cur}}
            + \log p_{\mathrm{config}}(\mathbf{c}') - \log p_{\mathrm{config}}(\mathbf{c})$
            \Comment{Eq.~\eqref{eq:birth-ratio-final}}
    \Statex \textit{Death move (remove a center, if $L > 1$):}
    \ElsIf{move $=$ death}
        \State Pick $l$ uniformly in $\{1,\dots,L\}$; $\mathbf{c}' \gets \mathbf{c} \setminus \{c_l\}$
        \State $\ell_{\mathrm{prop}} \gets \ell(\mathbf{c}', V_{\max})$
        \State $\log \alpha \gets \ell_{\mathrm{prop}} - \ell_{\mathrm{cur}}
            + \log p_{\mathrm{config}}(\mathbf{c}') - \log p_{\mathrm{config}}(\mathbf{c})$
    \Statex \textit{Scale move (update $V_{\max}$):}
    \ElsIf{move $=$ scale}
        \State Propose $V_{\max}' \gets V_{\max} + \sigma_V \xi$, $\xi \sim \mathcal{N}(0,1)$
        \If{$V_{\max}' \notin [V_{\max}^{\min}, V_{\max}^{\max}]$}
            \State Reject; \textbf{continue}
        \EndIf
        \State $\ell_{\mathrm{prop}} \gets \ell(\mathbf{c}, V_{\max}')$
        \State $\log \alpha \gets \ell_{\mathrm{prop}} - \ell_{\mathrm{cur}}$
    \EndIf
    \Statex \textit{Accept or reject:}
    \State Draw $u \sim \mathcal{U}(0,1)$
    \If{$\log u < \log \alpha$}
        \State Accept: update $\mathbf{c}$ (or $L$, $V_{\max}$) and
            $\ell_{\mathrm{cur}} \gets \ell_{\mathrm{prop}}$
    \Else
        \State Reject: keep current $\mathbf{c}$, $L$, $V_{\max}$
    \EndIf
    \State Record $\bigl(L, \mathbf{c}, V_{\max}, \ell_{\mathrm{cur}}\bigr)$
\EndFor
\State \Return the recorded chain, after discarding an initial burn-in
\end{algorithmic}
\end{algorithm}

%% file: sections/simulated_results.tex

\newcommand{\pcenterdirsurf}{figures/simulated_surf}   
\newcommand{\pcenterdirvol}{figures/simulated_vol}     
\newcommand{\pcellfrac}{0.40}                    
\newlength{\pcellw}                               

\newcolumntype{C}[1]{>{\centering\arraybackslash}m{#1}}

\newcommand{\pcell}[3]{%
  \includegraphics[width=\pcellw]{#1/tab_pcenter_#2_#3.png}}

\newcommand{\prow}[3]{%
  \rotatebox{90}{\textit{#3}} & \pcell{#1}{#2}{iso} & \pcell{#1}{#2}{aniso} \\[3pt]}

\newcommand{\pcfigure}[3]{%
  \begin{figure}[p]
    \centering
    \setlength{\tabcolsep}{2pt}
    \setlength{\pcellw}{\pcellfrac\linewidth}
    \begin{tabular}{@{}C{1.3em}C{\pcellw}C{\pcellw}@{}}
      & \textbf{Isotropic} & \textbf{Anisotropic} \\[2pt]
      \prow{#1}{RVOT}{RVOT}
      \prow{#1}{LV}{LV}
      \prow{#1}{RVpAPEX}{RV\,+\,APEX}
      \prow{#1}{RVOTpAPEX}{RVOT\,+\,APEX}
    \end{tabular}
    \caption{#3}
    \label{#2}
  \end{figure}}

\pcfigure{\pcenterdirvol}{fig:pcenter-vol}{%
Posterior probability of activation centers on the volumetric mesh, with
  isotropic (left) and anisotropic (right) conductivity. Two views of the heart are shown for each case. The colour scale is specific to each scenario. The black contour delimits the true stimulation zone.}
\pcfigure{\pcenterdirsurf}{fig:pcenter-surf}{%
  Posterior probability of activation centers on the surface mesh, with
  isotropic (left) and anisotropic (right) conductivity. Two views of the heart
  are shown for each case. The colour scale is specific to each scenario. The
  black contour delimits the true stimulation zone.}

%% file: sections/invivo-methods.tex
\subsubsection{Datasets description}
Three datasets were obtained from the EDGAR data repository \cite{EDGAR}, as released for the 2026 ECGi consortium data challenge \cite{2026dataChallenge}: Auckland, Halifax and Bratislava. In the following, the pacing sites (Auckland and Halifax) and the PVC origins (Bratislava) are collectively referred to as ectopies. A brief overview of each dataset is provided below:

\paragraph{Auckland In-vivo Porcine Pacing Dataset} 
The Auckland pig data is described in detail in \cite{bear2015forward}. In brief, three anaesthetised pigs (30–40 kg) underwent a midline sternotomy, and the heart was exposed and supported in a pericardial cradle. An epicardial sock containing 239 electrodes was positioned over the ventricles, after which the thorax was closed and air was expelled. A total of 184 electrodes mounted on flexible strips (BioSemi, The Netherlands; 30–45 mm spacing) were attached to the body surface. Epicardial and body-surface potentials were recorded simultaneously at a sampling frequency of 2 kHz, with signals band-pass filtered between 0.05 and 1000 Hz. Recordings were obtained during pacing from epicardial electrodes, resulting in 23 recordings across the three animals. ECG signals were filtered using a 30-point moving average filter. QRS complexes were manually identified and annotated. 

Following completion of the electrophysiological recordings, the heart was arrested and MRI scans of the heart and thorax were acquired to obtain experiment-specific geometric models of the body and epicardial surface. The heart was subsequently excised and perfusion-fixed with the epicardial sock in place. A multi-axis mechanical digitising arm (FARO Technologies, USA) was used to capture the three-dimensional epicardial surface and pacing electrode locations. These measurements were registered to the MRI coordinate system, and the epicardial electrode positions were projected onto the reconstructed epicardial surface. Body-surface electrode locations were identified from MRI-compatible markers. 

\paragraph{Halifax Human Pacing Dataset}
The Halifax human data is described in detail in \cite{halifax}. In brief, a patient underwent epicardial catheter mapping and ablation for ventricular tachycardia (VT). During the clinical electrophysiology procedure, 120-lead body-surface potential mapping was performed simultaneously with invasive electroanatomical mapping. Body-surface recordings were acquired during implantable cardioverter-defibrillator (ICD) pacing, catheter pacing from multiple epicardial locations (8 pacing sites used in this study). ECG signals were filtered using a 30-point moving average filter. QRS complexes were manually identified and annotated.

A preprocedure computed tomography (CT) scan was performed to obtain patient-specific anatomical information for construction of individualised torso–heart geometries. The CT-derived geometries were subsequently registered with the electroanatomical CARTO maps, allowing the true invasive pacing locations to be projected onto the reconstructed epicardial surface. 

\paragraph{Bratislava Human PVC Dataset} 
The Bratislava human data is described in detail in \cite{bratislava1} and \cite{bratislava2}. In brief, a grid of 8 by 16 electrodes, 64 on the chest and 64 on the back, was used to record ECG data from 7 patients undergoing PVC ablation therapy, with a sampling frequency of 1000 Hz. The duration of the ECG recordings varied from 5 to 20 minutes, depending on the PVC occurrence. After recording, the patients underwent a CT scan, so the exact positions of the electrodes were maintained. Geometric models of the torso and heart were provided, including a dedicated epicardial-only mesh and an epi-endocardial mesh. ECG data were filtered using a high-pass Blackman--Harris filter and a 50~Hz notch filter. R-peaks were found in each heartbeat by the Pan-Tompkins method. Each heartbeat was defined as the window of 550 ms around the R-peak. Subsequently, the heartbeats were clustered according to their morphology, using the L2 norm of their difference as a criterion function. Beats in the PVC cluster were averaged to obtain a representative heartbeat, that was provided in this database. The true PVC origin was estimated manually by a physician on the patient-specific ventricular model according to the description of the position of the successful radiofrequency ablation intervention.

\subsubsection{Methods and parameters}
For the Bratislava dataset, we performed volumetric reconstructions using the available epi-endocardial geometry. We compared the probabilistic outputs with those of a deterministic volumetric potential-based reconstruction (see Section~\ref{sec:baseline}). For the Auckland and Halifax datasets, only an epicardial envelope geometry was available, so all reconstructions were performed with surface models.

In addition to the standard MCMC reconstruction (denoted MCMC), we considered a constrained variant, denoted MCMC+1stim, in which the sampler is restricted to a single center ($L_{\max} = 1$), i.e.\ to a single stimulation site.

Activation times (ATs) were defined from inverse reconstructed electrograms as a confidence-weighted combination of the time of minimum QRS-wave derivative and an estimate of the correlation-based time-delay between neighbouring QRS morphologies, a method that has been shown to improve AT estimation from inverse reconstructions \cite{Duchateau2016}. ATs were computed relative to the QRS onset. The ectopy location was defined from inverse reconstructed ATs as the center of the area covered by the first 10\% of total activation. In the case of two disconnected early activating regions, we used only the largest contiguous region. For the MCMC methods, the ectopy location was defined as the mesh node with the highest posterior probability of hosting an earliest activation site. 

\paragraph{Parameters and calibration}
The conductivity values for both the volumetric and surface transfer matrices are the same as in the in-silico tests. For the epicardial model, we again set $\alpha = 0.1$. Since no volumetric heart geometry was available for the Halifax and Auckland data, we used a uniform thickness parameter $h = 5$~mm over the whole heart surface, which introduces additional modeling errors. 

Since the measured BSPMs are expressed in physical units while the forward model is non-dimensional, the observations are first rescaled by a factor $K$, computed without any biophysical knowledge. This factor is the ratio between the standard deviation of the measured BSPMs, over all electrodes and time steps of the QRS window, and the mean standard deviation of BSPMs generated for $500$ randomly drawn single centers with radii of $10$, $20$, $30$ and $50$~mm. The plateau amplitude $V_{\max}$, sampled as in the in-silico experiments, contributes to correcting the remaining amplitude mismatch.

The other MCMC parameters remain identical to Table~\ref{tab:config}, except for three of them. The maximal number of centers is set to $L_{\max} = 3$, the number of SVD modes to $k = 30$, and  the observation standard deviation $\sigma_{\mathrm{obs}}$ is calibrated for each dataset based on the acceptance rate $30$\% of the center moves, which gives $\sigma_{\mathrm{obs}} = 0.02$ for Auckland and $\sigma_{\mathrm{obs}} = 0.01$ for Bratislava and Halifax.

\paragraph{Baseline deterministic reconstructions}
\label{sec:baseline}
Baseline deterministic reconstructions were performed using potential-based methods described in Section \ref{sec:potential based methods}, combined with a first order Tikhonov regularization term on the electrical potential on the heart. For surface reconstructions, we used the meshless method of fundamental solutions (MFS) \cite{Wang2011b} for solving \eqref{optim ECGi} under the PDE constraint \eqref{laplace}. For volumetric reconstructions, the PDE constraint \eqref{bidomain}, discretized with finite elements, was used.

\paragraph{High posterior probability regions and their area}
Let $\hat\pi_i$ denote the posterior probability that mesh node $i$ hosts an earliest activation site, estimated as the fraction of post-burn-in iterations in which node $i$ is a center, and let $\tilde\pi_i = \hat\pi_i / \max_j \hat\pi_j$ be its value relative to the maximum. We extend $\tilde\pi$ to the whole ventricular surface $\mathcal S$ by linear interpolation on each triangular face. For a relative threshold $q \in (0,1]$, the high posterior probability region is defined as
\begin{equation}
\mathcal{R}_{q} =
\left\{
\mathbf{x}\in\mathcal{S} :
\tilde\pi(\mathbf{x}) \geq q
\right\},
\end{equation}
whose boundary is obtained by clipping the mesh faces along the level line $\tilde\pi = q$. Note that $q$ is a fraction of the maximal posterior probability, not a probability mass.

When $\mathcal R_q$ has several disconnected components $\mathcal C_1, \dots, \mathcal C_m$, only the one with the largest posterior mass is retained,
\begin{equation}
\mathcal R_q^\star = \mathcal C_{k^\star}, \qquad
k^\star = \operatorname*{argmax}_{k} \sum_{f \in \mathcal C_k} |f|\, \tilde\pi_f,
\end{equation}
where the sum runs over the (clipped) faces $f$ of the component, $|f|$ is the area of face $f$ and $\tilde\pi_f$ the mean of $\tilde\pi$ over its vertices. The area of the region at threshold $q$ is then
\begin{equation}
|\mathcal R_q^\star| = \sum_{f \in \mathcal R_q^\star} |f|.
\end{equation}
Repeating this procedure for a set of thresholds $q$ yields nested regions and their areas.

\paragraph{Statistical Methods}
Localization error was computed as the Euclidean distance between reconstructed and measured ectopy locations. Statistical comparisons were performed separately for each dataset, accounting for the paired nature of the observations, as each ectopic beat was evaluated with every reconstruction method. Localization errors were compared between the three reconstruction methods (deterministic, MCMC and MCMC+1stim) and the three datasets with a two-way repeated-measures mixed-effects model (restricted maximum likelihood), with the ectopic beat as the matched subject and without assuming sphericity. For one Bratislava patient (P024), neither the MCMC nor the MCMC+1stim reconstruction allowed the ectopic focus to be localized: the highest posterior probability was spread around the rim of the RVOT, so that no single site could be meaningfully extracted, and the corresponding localization errors were not meaningful; these two values were therefore excluded from the analysis of localization errors, while the deterministic result for this patient was retained. A mixed-effects model was used rather than a repeated-measures ANOVA so that this ectopy could be kept in the model despite the missing values. Pairwise comparisons between methods within each dataset were performed with \v{S}id\'ak's multiple comparisons test. Analyses were performed in GraphPad Prism. Localization errors are described using the median and interquartile range (IQR).

For binary localization outcomes (well localized, localization error $\leq$ 10~mm; and region of interest (ROI) localized, localization error $\leq$ 30~mm), differences between the three methods were assessed using Cochran's Q test. When an overall difference was observed, pairwise comparisons were performed using exact McNemar tests, with the Holm method used to correct for multiple pairwise comparisons. Localization performance was expressed as the number and percentage of successfully localized ectopies. Statistical significance was defined as p$<$0.05.

%% file: sections/invivo_results.tex
\subsubsection{PVC localization} 

\newcommand{\pcinvivodir}{figures/invivo_good}
\newcommand{\pcinvivodirtwo}{figures/invivo_bad}

\newcommand{\pcinvivofrac}{0.29}
\newlength{\pcinvivow}

\newcommand{\pcinvivoimage}[2]{%
  \includegraphics[width=\pcinvivow]{%
    \pcinvivodir/tab_pcenter_#1_#2.png}}

\newcommand{\pcinvivoimagetwo}[2]{%
  \includegraphics[width=\pcinvivow]{%
    \pcinvivodirtwo/tab_pcenter_#1_#2.png}}

\newcommand{\pcinvivorow}[2]{%
  \rotatebox[origin=c]{90}{\textit{#2}} &
  \pcinvivoimage{#1}{Auckland} &
  \pcinvivoimage{#1}{Halifax} &
  \pcinvivoimage{#1}{Bratislava} \\[3pt]}

\newcommand{\pcinvivorowtwo}[2]{%
  \rotatebox[origin=c]{90}{\textit{#2}} &
  \pcinvivoimagetwo{#1}{Auckland} &
  \pcinvivoimagetwo{#1}{Halifax} &
  \pcinvivoimagetwo{#1}{Bratislava} \\[3pt]}

\newcommand{\pcinvivoLE}[2]{%
  \setbox0=\hbox{#1}%
  \makebox[0pt][l]{\usebox0}%
  \makebox[\wd0][l]{\hspace{0.366\wd0}\makebox[0pt][c]{\raisebox{2pt}{\scriptsize LE = #2~mm}}}}

\newcommand{\pcinvivorowLE}[5]{%
  \rotatebox[origin=c]{90}{\textit{#2}} &
  \pcinvivoLE{\pcinvivoimage{#1}{Auckland}}{#3} &
  \pcinvivoLE{\pcinvivoimage{#1}{Halifax}}{#4} &
  \pcinvivoLE{\pcinvivoimage{#1}{Bratislava}}{#5} \\[3pt]}

\newcommand{\pcinvivoATrowLE}[3]{%
  \rotatebox[origin=c]{90}{\textit{Deterministic}} &
  \pcinvivoLE{\pcinvivoimage{MFS}{Auckland}}{#1} &
  \pcinvivoLE{\pcinvivoimage{MFS}{Halifax}}{#2} &
  \pcinvivoLE{\pcinvivoimage{VOL}{Bratislava}}{#3} \\[3pt]}

\newcommand{\pcinvivorowLEtwo}[5]{%
  \rotatebox[origin=c]{90}{\textit{#2}} &
  \pcinvivoLE{\pcinvivoimagetwo{#1}{Auckland}}{#3} &
  \pcinvivoLE{\pcinvivoimagetwo{#1}{Halifax}}{#4} &
  \pcinvivoLE{\pcinvivoimagetwo{#1}{Bratislava}}{#5} \\[3pt]}

\newcommand{\pcinvivoATrowLEtwo}[3]{%
  \rotatebox[origin=c]{90}{\textit{Deterministic}} &
  \pcinvivoLE{\pcinvivoimagetwo{MFS}{Auckland}}{#1} &
  \pcinvivoLE{\pcinvivoimagetwo{MFS}{Halifax}}{#2} &
  \pcinvivoLE{\pcinvivoimagetwo{VOL}{Bratislava}}{#3} \\[3pt]}

\newcommand{\pcinvivoATrow}{%
  \rotatebox[origin=c]{90}{\textit{Deterministic}} &
  \pcinvivoimage{MFS}{Auckland} &
  \pcinvivoimage{MFS}{Halifax} &
  \pcinvivoimage{VOL}{Bratislava} \\[3pt]}

\newcommand{\pcinvivoATrowtwo}{%
  \rotatebox[origin=c]{90}{\textit{Deterministic}} &
  \pcinvivoimagetwo{MFS}{Auckland} &
  \pcinvivoimagetwo{MFS}{Halifax} &
  \pcinvivoimagetwo{VOL}{Bratislava} \\[3pt]}

\newcommand{\pcinvivofigure}[3]{%
  \begin{figure}[htbp]
    \centering
    \setlength{\tabcolsep}{2pt}
    \setlength{\pcinvivow}{\pcinvivofrac\linewidth}
    \begin{tabular}{@{}
      >{\centering\arraybackslash}m{2em}
      >{\centering\arraybackslash}m{\pcinvivow}
      >{\centering\arraybackslash}m{\pcinvivow}
      >{\centering\arraybackslash}m{\pcinvivow}
      @{}}
      & \textbf{Auckland} & \textbf{Halifax} & \textbf{Bratislava} \\[2pt]
      \pcinvivorowLE{MCMC}{MCMC}{2.9}{7.9}{6.7}
      \pcinvivorowLE{MCMCp1stim}{MCMC+1stim}{2.8}{4.1}{4.9}
      \pcinvivoATrowLE{15.7}{33.0}{20.5}
    \end{tabular}
    \caption{#3}
    \label{#2}
  \end{figure}}

\newcommand{\pcinvivofiguretwo}[3]{%
  \begin{figure}[htbp]
    \centering
    \setlength{\tabcolsep}{2pt}
    \setlength{\pcinvivow}{\pcinvivofrac\linewidth}
    \begin{tabular}{@{}
      >{\centering\arraybackslash}m{2em}
      >{\centering\arraybackslash}m{\pcinvivow}
      >{\centering\arraybackslash}m{\pcinvivow}
      >{\centering\arraybackslash}m{\pcinvivow}
      @{}}
      & \textbf{Auckland} & \textbf{Halifax} & \textbf{Bratislava} \\[2pt]
      \pcinvivorowLEtwo{MCMC}{MCMC}{34.0}{29.2}{51.1}
      \pcinvivorowLEtwo{MCMCp1stim}{MCMC+1stim}{34.0}{15.2}{54.4}
      \pcinvivoATrowLEtwo{30.2}{54.8}{70.9}
    \end{tabular}
    \caption{#3}
    \label{#2}
  \end{figure}}

\pcinvivofigure{\pcenterinvivogood}{fig:pcenter-invivo}{Examples of good localization for the three experimental and clinical datasets (Auckland, Halifax and Bratislava): posterior probability of the earliest activation sites with MCMC (first row) and MCMC+1stim (second row). For MCMC and MCMC+1stim, colours show the nested posterior probability regions, i.e.\ the regions where the posterior probability of hosting an earliest activation site exceeds $q = 0.1, 1, 5, 10, 30, 50$ and $90\%$ of its maximum (colour bar).  The third row presents activation maps from deterministic ECGi reconstructions: MFS for Auckland and Halifax, and the volumetric method for Bratislava. For deterministic reconstructions, colours show the activation time in ms. Black spheres mark the true ectopy locations and green spheres mark the earliest activation site from deterministic reconstructions. Isolines are plotted every 5~ms. The localization error (LE) of each reconstruction is given below the heart in each panel.}

\pcinvivofiguretwo{\pcenterinvivobad}{fig:pcenter-invivotwo}{Examples of poor localization for the three experimental and clinical datasets (Auckland, Halifax and Bratislava). Layout, including the localization error (LE) below each heart, is the same as in Fig.~\ref{fig:pcenter-invivo}.}

Figure~\ref{fig:pcenter-invivo} shows representative cases in which the proposed method performed well, one for each of the in-vivo datasets. The MCMC and MCMC+1stim reconstructions outperformed the deterministic reconstruction in all cases, with the ectopic source clearly identified. For MCMC and MCMC+1stim, the high posterior probability regions ($q = 30$\%, 50\% or 90\%) were compact and concentric around a single site, though lower posterior probability regions were more dispersed with MCMC than with MCMC+1stim. 

Figure~\ref{fig:pcenter-invivotwo} illustrates the typical failure modes for the MCMC method. In some cases the target looks convincing, compact and well defined, but lies far from the true site, which falls outside all but the lowest-threshold regions (Auckland). In such cases, the deterministic reconstruction was usually offset as well, and in a similar location to the MCMC target, suggesting a shared source of error such as the forward model rather than a failure of the sampler. In other cases, MCMC reconstructed several candidate targets (Halifax) or a single dispersed region (Bratislava). One of the targets was then usually correct, or the dispersed region covered the true site, although at the cost of a larger target area. Constraining the reconstruction to a single stimulation site (MCMC+1stim) guarantees a single target, and this can fix it on the correct candidate (Halifax), but not always: for Bratislava, the constrained reconstruction converged to a compact region far from the true ectopy. The deterministic reconstructions tended to likewise be well off the mark in these cases.


\begin{figure}[htbp]
    \centering
    \includegraphics[width=0.75\linewidth]{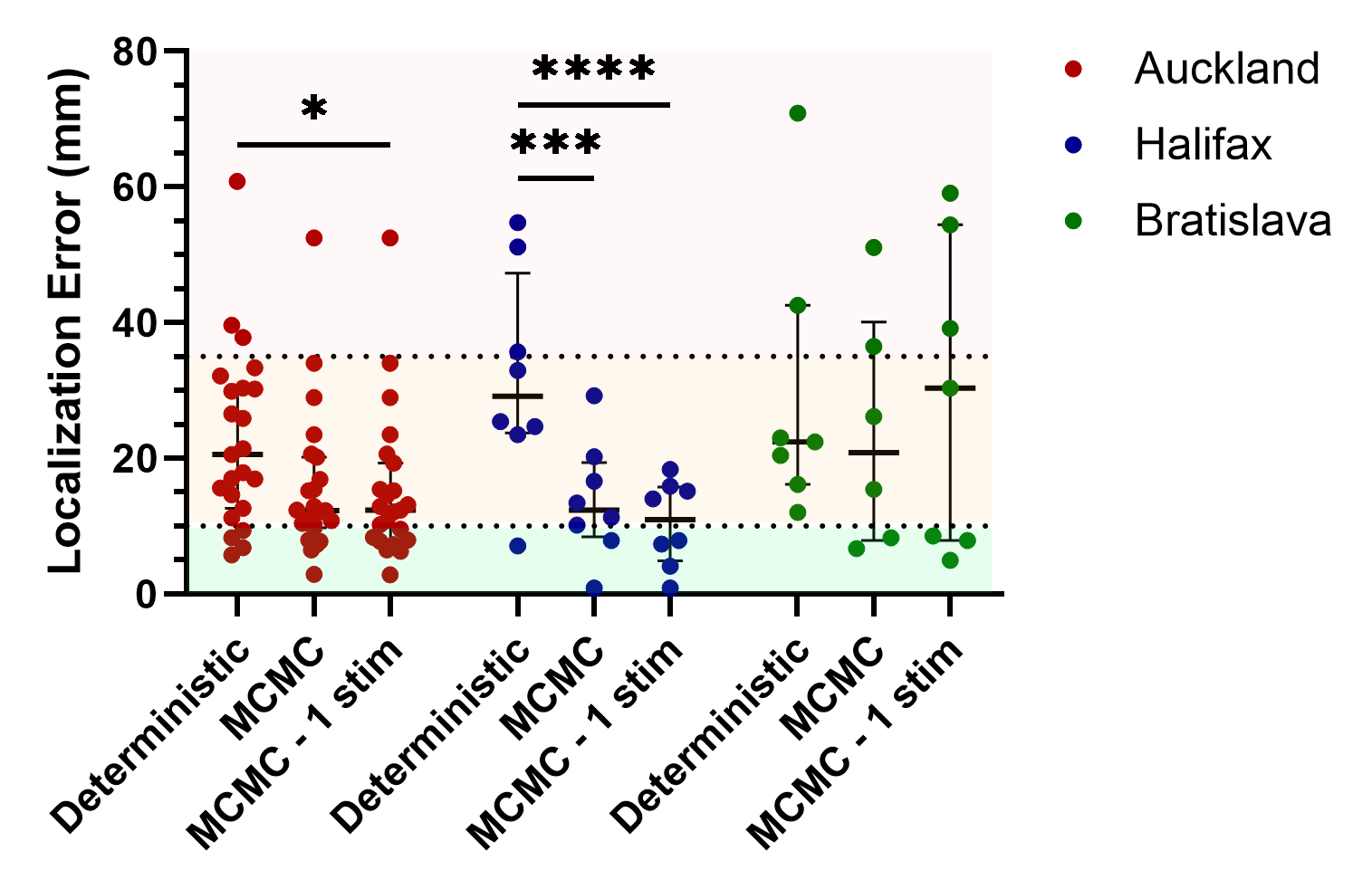}
    \caption{Localization error (LE, mm) for the three datasets
    (Auckland, Halifax and Bratislava) and the three reconstruction
    methods (deterministic, MCMC and MCMC+1stim). Individual points represent
    the localization error for each ectopic beat, with summary values
    shown as median and interquartile range. Horizontal dotted
    lines indicate the 10 mm and 30 mm localization thresholds, with shaded regions distinguishing well-localized ectopies
    (LE $\leq$ 10 mm, green), ROI-localized ectopies (LE $\leq$ 30 mm, orange), and ectopies not localized (LE $>$ 30 mm, red).
    Asterisks indicate statistically significant differences
    between the indicated groups.}
    \label{fig:localization-error}
\end{figure}

Compared with the deterministic reconstructions, the proposed MCMC method reduced localization errors for all ectopies in the two datasets with epicardial pacing (Figure~\ref{fig:localization-error}). Overall, the reconstruction method had a significant effect on localization error (mixed-effects model, p$<$0.0001). Median [IQR] localization errors decreased from 20.6 [13.6--30.3] to 12.3 [10.0--18.5]~mm for Auckland (p=0.037), and from 29.2 [24.4--39.6] to 12.4 [9.6--17.5]~mm for Halifax (p=0.0003). Constraining the reconstruction to a single stimulation site (MCMC+1stim) gave similar median errors, 12.3 [8.2--17.4]~mm for Auckland (p=0.022) and 11.0 [6.5--15.4]~mm for Halifax (p$<$0.0001), with no significant difference between the two MCMC approaches (p$\geq$0.99 for both). For the Bratislava dataset of endocardial PVCs, localization errors were 22.4 [18.3--32.8]~mm with the volumetric deterministic method, 20.8 [10.1--33.9]~mm with MCMC and 19.4 [8.0--37.0]~mm with MCMC+1stim (six ectopies, patient P024 being excluded for the MCMC methods as neither reconstruction allowed the ectopic focus to be localized), with no significant difference between methods (p=0.90 for MCMC and p=0.92 for MCMC+1stim versus the deterministic method). 

The relevance of these reductions in localization errors was evaluated by comparing the well-localized and region of interest (ROI) localized ectopies in Table \ref{tab:localization}. Well-localized is defined as having a localization error less than or equal to 10 mm,  the approximate diameter of a radiofrequency  ablation lesion. ROI localized is defined as a localization error less than or equal to 30 mm, a relatively small region of interest to map with conventional electro-anatomical mapping. For the Bratislava data, there was an additional requirement that the ectopy be localized in the correct ventricle. 

For the two datasets comprising epicardially localized ectopies (Auckland and Halifax), the proportion of well-localized ectopies increased from 17\% to 26\% in Auckland and from 13\% to 25\% in Halifax using MCMC, reaching 35\% and 50\%, respectively, with MCMC+1stim. Although these improvements were not statistically significant, they indicate a consistent trend towards improved spatial accuracy with the proposed methods. More notably, ROI localization increased from 70\% to 91\% for Auckland and from 50\% to 100\% for Halifax using MCMC. The overall differences between reconstruction methods were statistically significant for both datasets (Cochran's Q test, p=0.0067 and p=0.0183, respectively). However, pairwise comparisons did not reach statistical significance. The additional single-stimulation constraint did not further improve ROI localization, which remained unchanged compared with MCMC alone. Overall, these findings suggest that MCMC particularly improves identification of the potential region of origin for epicardial ectopies, while the additional single-stimulation constraint offers a further improvement in precise spatial localization.

For the Bratislava dataset, comprising endocardially localized ectopies, the deterministic volumetric reconstruction did not well localize any ectopy, and localized 3 of the 7 ectopies (43\%) to the ROI. MCMC well localized 2 ectopies (29\%) and localized 4 (57\%) to the ROI, and MCMC+1stim well localized 3 ectopies (43\%), which were also the only ones localized to the ROI. These differences were not statistically significant (Cochran's Q test, p=0.097 for well-localized and p=0.72 for ROI-localized ectopies). 
 
\begin{table}[htbp]
\centering
\renewcommand{\arraystretch}{1.5}
\setlength{\tabcolsep}{8pt}

\begin{tabular}{c l c c c}
\hline
 & & \textbf{Total} &
 \textbf{Well localized } &
 \textbf{ROI localized } \\
\hline

\multirow{3}{*}{\rotatebox[origin=c]{90}{\textbf{Auckland}}}
 & Deterministic        & 23 & 4 (17) & 16 (70) \\
 & MCMC        & 23 & 6 (26) & 21 (91) \\
 & MCMC+1stim  & 23 & 8 (35) & 21 (91) \\
\hline

\multirow{3}{*}{\rotatebox[origin=c]{90}{\textbf{Halifax}}}
 & Deterministic         & 8 & 1 (13) & 4 (50)  \\
 & MCMC        & 8 & 2 (25) & 8 (100) \\
 & MCMC+1stim  & 8 &  4 (50) & 8 (100) \\
\hline

\multirow{3}{*}{\rotatebox[origin=c]{90}{\textbf{Bratislava}}}
 & Deterministic  & 7 & 0 (0) & 3 (43) \\
 & MCMC        & 7 & 2 (29) & 4 (57) \\
 & MCMC+1stim  & 7 & 3 (43) & 3 (43) \\
\hline

\end{tabular}
\caption{Localization performance for the three datasets and reconstruction methods presented as \# (\%). Well localized ectopies are defined as those $\leq$10~mm of the true location, and region of interest (ROI) localized is defined as those $\leq$30~mm. The deterministic method is MFS for Auckland and Halifax and the volumetric reconstruction for Bratislava. For the Bratislava dataset, an added criterion for all methods was for the ectopy to be localized in the correct ventricle; patient P024, for which the MCMC reconstructions did not allow the ectopic focus to be localized, is counted as not localized for the MCMC methods. }
\label{tab:localization}
\end{table}

\subsubsection{Size and Coverage of the High Posterior Probability Regions}

\newcommand{\relabelx}[2]{%
  \begin{tikzpicture}
    \node[anchor=south west, inner sep=0] (img) at (0,0)
      {\includegraphics[width=\textwidth]{#1}};
    \begin{scope}[x={(img.south east)}, y={(img.north west)}]
      \fill[white] (0.24,0.0) rectangle (0.70,0.10);
      \node[font=\sffamily\bfseries\scriptsize] at (0.47,0.05) {#2};
    \end{scope}
  \end{tikzpicture}}

\begin{figure}[htbp]
    \centering
    \begin{subfigure}[t]{0.48\textwidth}
        \centering
        \relabelx{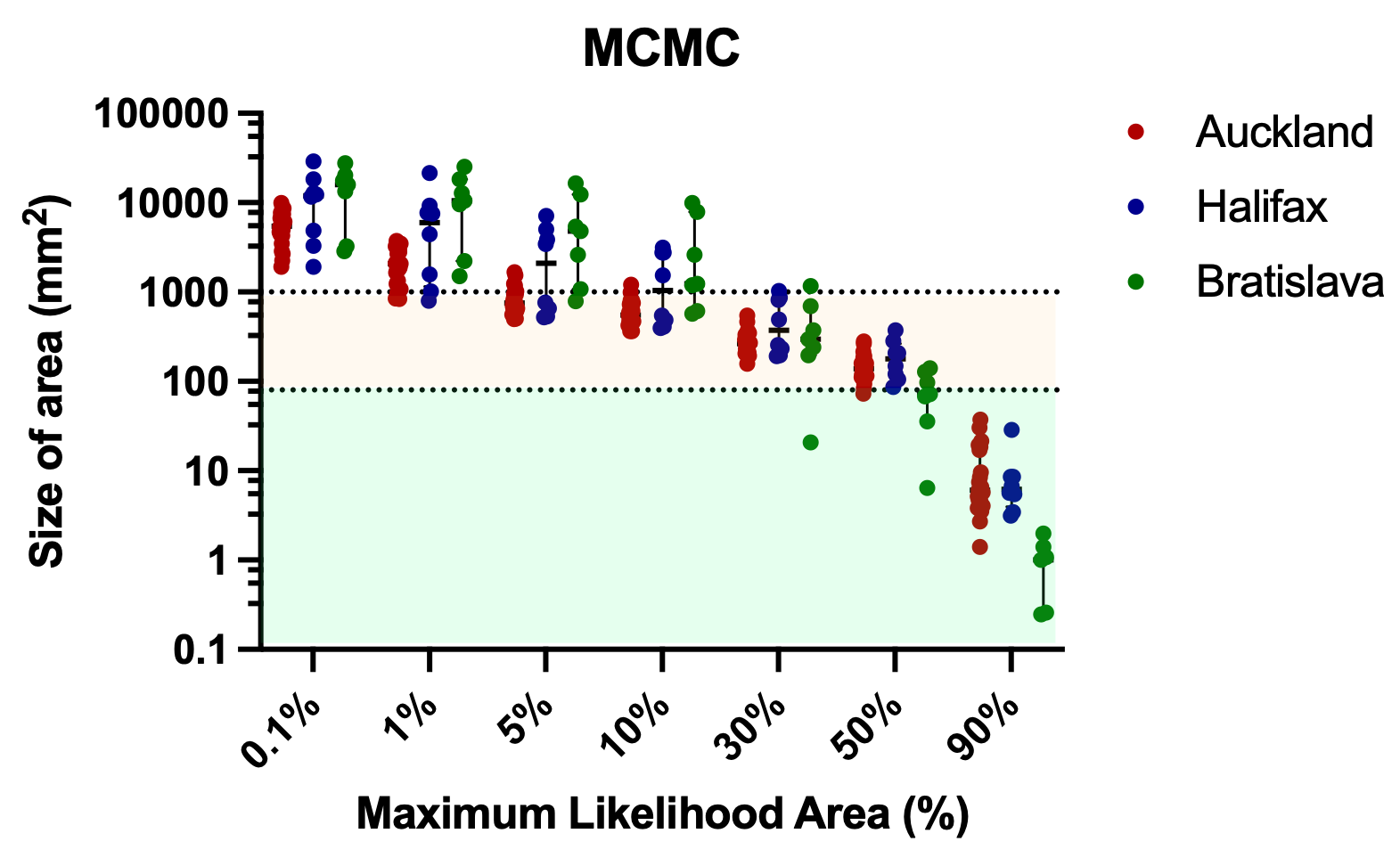}{Relative threshold \textit{q} (\%)}
    \end{subfigure}
    \begin{subfigure}[t]{0.48\textwidth}
        \centering
        \relabelx{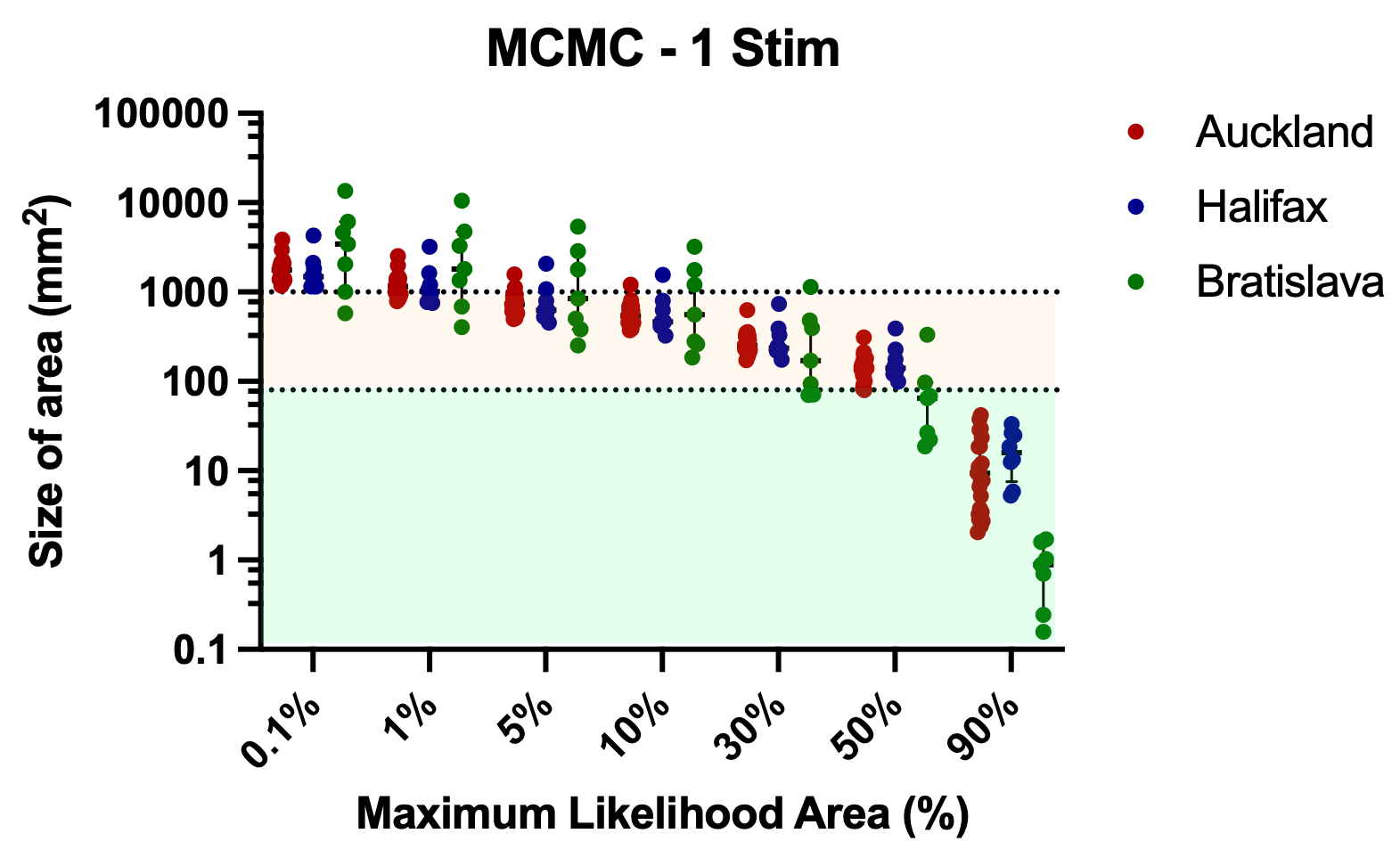}{Relative threshold \textit{q} (\%)}
    \end{subfigure}
    \caption{
    Area of the high posterior probability region as a function of the relative threshold $q$, for the three datasets, with MCMC (left) and MCMC+1stim (right).
    The areas are compared with the approximate
    surface areas of conventional radiofrequency (RF) ablation
    lesions and stereotactic arrhythmia radioablation (STAR)
    treatment volumes. The shaded regions indicate the
    corresponding reference areas for RF ablation (green) and STAR (yellow).
    }\label{fig:ML_region_size}
\end{figure}

The area of the high posterior probability region $\mathcal R_q^\star$ varied with the relative threshold $q$ and the dataset considered (Figure~\ref{fig:ML_region_size}). At lower thresholds, the high posterior probability regions were generally larger, extending well beyond the dimensions of the target volumes used in STAR. Increasing the threshold naturally reduced the area across all three datasets, going below the dimensions of the target volumes used in STAR for $q$ between $10$\% and $30$\%, and below the size of conventional radio-frequency ablation lesions for $q = 90$\%.

\newcommand{\relabely}[6]{%
  \begin{tikzpicture}
    \node[anchor=south west, inner sep=0] (img) at (0,0)
      {\includegraphics[width=\textwidth]{#1}};
    \begin{scope}[x={(img.south east)}, y={(img.north west)}]
      \fill[white] (#3,#4) rectangle (#5,#6);
      \node[rotate=90, font=\sffamily\bfseries\small]
        at ({(#3+#5)/2},{(#4+#6)/2}) {#2};
    \end{scope}
  \end{tikzpicture}}

\begin{figure}[htbp]
    \centering
    \begin{subfigure}[t]{0.4\textwidth}
        \centering
        \relabely{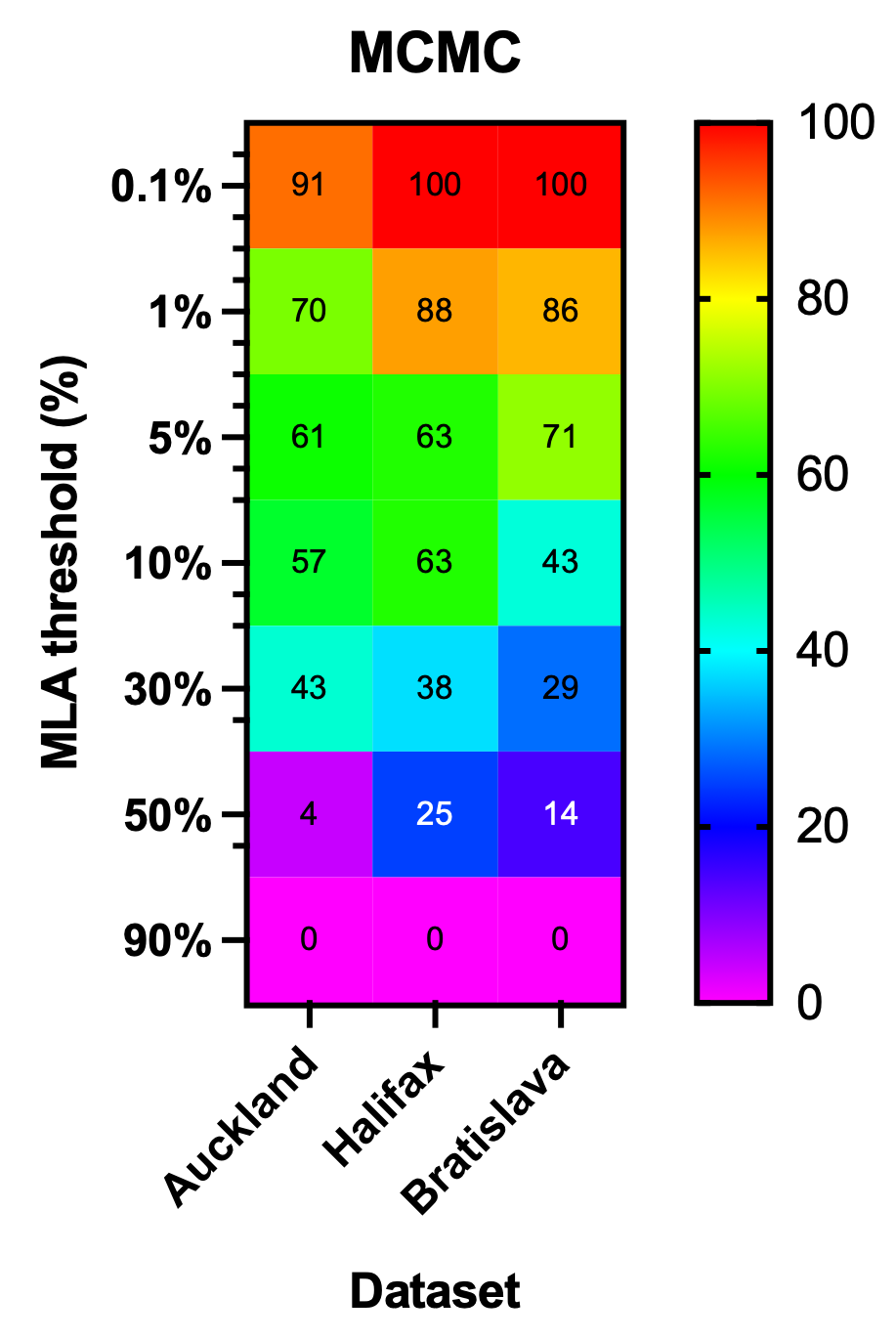}
                 {Relative threshold \textit{q} (\%)}
                 {0.}{0.35}{0.10}{0.75}
    \end{subfigure}
    \begin{subfigure}[t]{0.4\textwidth}
        \centering
        \relabely{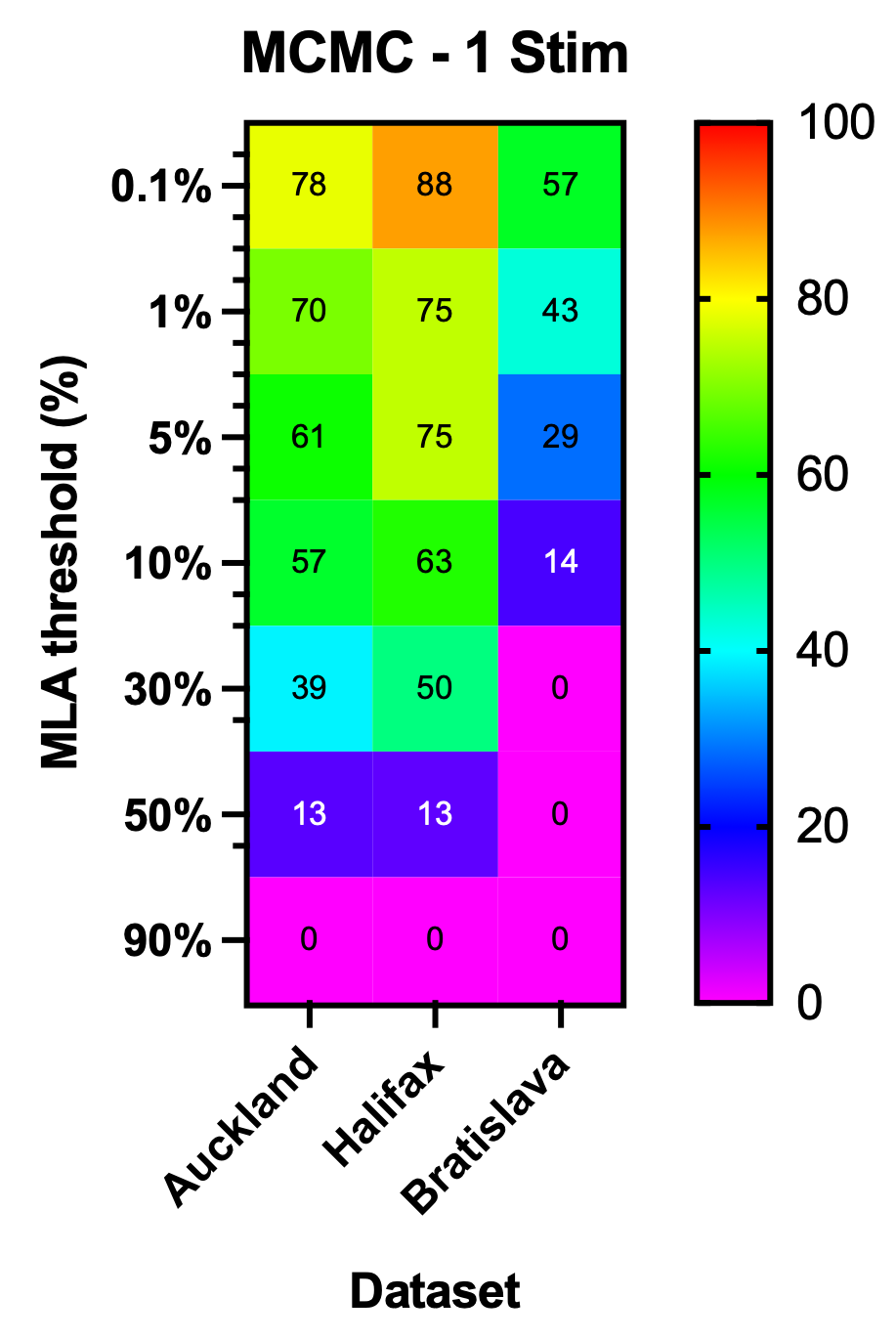}
                 {Relative threshold \textit{q} (\%)}
                 {0.0}{0.35}{0.10}{0.75}
    \end{subfigure}
    \caption{
    Percentage of ectopic activation sites located within
    the high posterior probability regions as a function of the relative threshold $q$, for the Auckland, Halifax and Bratislava
    datasets, with MCMC (left) and MCMC+1stim (right). Higher percentages indicate that
    more ectopic activation sites are contained within
    the corresponding high posterior probability regions.
    Both panels use the same color scale (0--100\%).
    }    \label{fig:ectopy_inclusion}
\end{figure}

The number of ectopies contained within the high posterior probability region decreased with increasing threshold for both MCMC reconstruction approaches and across all three datasets (Figure~\ref{fig:ectopy_inclusion}). At the lowest threshold ($q = $ 0.1\%), the high posterior probability region of MCMC included 91.3\%, 100\% and 100\% of ectopies in the Auckland, Halifax and Bratislava datasets, respectively, compared with 78.3\%, 87.5\% and 57.1\% with MCMC+1stim. MCMC+1stim tended to produce more spatially constrained high posterior probability regions, thus encompassing smaller portions of the myocardium (Figure~\ref{fig:ML_region_size} and examples shown in Figures~\ref{fig:pcenter-invivo} and \ref{fig:pcenter-invivotwo}).  Therefore, the decreased proportion of ectopies contained within the low posterior probability regions does not necessarily reflect a decreased localization accuracy. 

For high posterior probability regions with a size comparable to STAR target volumes ($q = 10$\%), the proportion of included ectopies did not differ between MCMC and MCMC+1stim for the Auckland and Halifax data. However, it was substantially reduced for the Bratislava data with MCMC+1stim (43\% vs 14\%), corresponding to the more spatially dispersed probability obtained with MCMC, which allows several stimulation sites (1240 [613,7876] vs 560 [263,1760] mm$^2$). It would seem that for endocardial ectopies, allowing greater uncertainty in the ectopy location yields a broader probability region, which more often contains the actual ectopy sites. In contrast, for epicardial pacing, MCMC+1stim provides more spatially restricted high posterior probability regionuencys, potentially offering a more useful definition of the arrhythmogenic region without reducing the proportion of ectopic activation sites they contain.